\documentclass[journal,onecolumn]{IEEEtran}
\usepackage{amsmath,amsfonts,amsthm,amssymb}
\usepackage{mathrsfs}
\usepackage{algorithmic}
\usepackage{algorithm}

\usepackage[caption=false,font=normalsize,labelfont=sf,textfont=sf]{subfig}
\usepackage{tikz}
\usetikzlibrary{matrix,positioning,decorations.markings,shapes.geometric}
\usepackage{pgfplots}
\pgfplotsset{compat=1.18}
\usepackage{color}
\usepackage{stfloats}
\usepackage{url}
\usepackage{graphicx}
\usepackage{cite}
\usepackage{booktabs}  % package for \toprule and bottomrule

\theoremstyle{plain}
\newtheorem{theorem}{Theorem}
\newtheorem{lemma}[theorem]{Lemma}
\newtheorem{coro}[theorem]{Corollary}

\theoremstyle{definition}                   
\newtheorem{definition}{Definition}
\newtheorem{construction}{Construction}

\theoremstyle{remark}

\newtheorem{example}{Example}

\newcommand{\be}{\mathbf{e}}

\newcommand{\sX}{\mathcal{X}}

\newcommand{\sV}{\mathcal{V}}
\newcommand{\sE}{\mathcal{E}}

\newcommand{\FF}[1]{\mathbb{F}_{\!#1}}
\newcommand{\sF}[1]{\mathbf{F}_{#1}}
\newcommand{\sP}[1]{\mathbf{P}_{#1}}
\newcommand{\sH}{\mathcal{H}}

\newcommand{\mV}[1]{\mathcal{R}_{#1}}
\DeclareMathOperator{\Span}{span}

\begin{document}

\title{Access-optimal Functional-repair \\ Regenerating Codes}
\author{Minhan~Gao and Kenneth~W.~Shum%
\thanks{M. Gao is with the Faculty of Computer Science and
Artificial Intelligence, Shenzhen University of Advanced Technology
(e-mail: gaominhan@suat-sz.edu.cn).}%
\thanks{K. W. Shum is with the School of Science and Engineering,
The Chinese University of Hong Kong, Shenzhen
(e-mail: wkshum@cuhk.edu.cn).}%
}

\maketitle

\begin{abstract}
In this paper, we study access-optimal functional-repair regenerating codes for a single node failure, where each helper node directly transmits selected stored symbols without local computation. For arbitrary integer parameters $1\leq k\leq d\leq n-1$ and $d-k+1\leq\alpha\leq d$, we construct codes with $\beta=1$ that attain the classical cut-set bound, covering all corner points of the storage-bandwidth tradeoff curve as $\alpha$ varies. The helper nodes are selected according to a causal rule, and we establish the optimality of the construction under this rule. The codes preserve the data-recovery property under an arbitrarily long sequence of repairs over a fixed finite field, with bounded memory. We further give an explicit sufficient field-size bound by identifying the rank requirements needed to maintain recovery through subsequent repairs. The code construction and its recovery guarantees have been formalized in Lean~4.
\end{abstract}

\section{Introduction}
\label{sec:intro}
Erasure codes are used in distributed storage systems to protect data against node failures. Consider a file of $B$ symbols stored in encoded form across $n$ nodes. Each node stores $\alpha$ symbols, and the file can be recovered from any $k$ nodes. When a node fails, the newcomer can reconstruct its content by downloading all the symbols stored in $k$ surviving nodes and recovering the original file, which requires downloading $k\alpha$ symbols to reconstruct $\alpha$ lost symbols.

Regenerating codes were introduced by Dimakis \emph{et al.}~\cite{DGWR2010} to study the tradeoff between storage per node and repair bandwidth. During repair, a newcomer downloads $\beta$ symbols from each of $d$ helper nodes, giving a total repair bandwidth of $d\beta$. The original  regenerating code construction~\cite{DGWR2010} allows functional repair, under which the newcomer may store different encoded data from the failed node, provided that the repaired system retains the recovery property and supports subsequent repairs. An information-flow-graph analysis gives the cut-set bound

\[
B\leq\sum_{j=0}^{k-1}\min\{\alpha,(d-j)\beta\},
\]

which is achievable under functional repair over sufficiently large finite fields~\cite{Wu10}. Later, Ahmad and Wang~\cite{AhmadWang} showed that, for certain parameters, actively selecting the helper nodes can increase the achievable file size beyond this bound.

The two extreme points of this tradeoff, the minimum-storage regenerating (MSR) point and the minimum-bandwidth regenerating (MBR) point, have received substantial attention~\cite{rashmi2011optimal,suh2011exact,SRKR10f,YeB17}. A more restrictive repair model is exact repair, in which the newcomer reconstructs the content of the failed node. Both the MSR and MBR points can be attained under exact repair. However, exact repair cannot attain the functional-repair cut-set bound at all interior points~\cite{SRKR12}. For example, Tian~\cite{Tian2014} characterized the rate region of $(4,3,3)$ exact-repair regenerating codes and established a gap between the two repair models. Outer bounds for more general parameters also show a non-vanishing gap between the exact-repair and functional-repair tradeoffs~\cite{Sasidharan2016}. Functional repair therefore has an advantage at interior points of the storage-bandwidth tradeoff.

Reading stored data requires additional I/O operations at the helper nodes, and the amount of data read may exceed the amount of data transmitted during repair. In help-by-transfer (HBT) repair, each helper node reads selected stored symbols and sends them directly to the newcomer, without accessing any other stored symbols. A code with HBT repair is therefore access-optimal if it attains the optimal repair bandwidth. Access-optimal functional repair at the MSR point was studied in~\cite{SH12,HLSZ18}. Hollmann~\cite{hollmann2025family} constructed a family of optimal linear functional-repair codes for $k=d=n-1$ and showed that these codes admit HBT repair. The construction in~\cite{previous-paper} gives access-optimal HBT functional-repair codes for arbitrary $k$ with $d=n-1$, attaining the corresponding points on the cut-set bound. It supports an unbounded number of repairs over a fixed finite field.

In this paper, we extend the access-optimal HBT functional-repair construction in~\cite{previous-paper} to general $d$, with one failed node repaired at a time. The code construction consists of a signal-flow graph construction and a corresponding linear representation. When $d=n-1$, all surviving nodes participate in repair, and the linking required for recovery can use repair edges from all surviving nodes. When $d<n-1$, these edges are restricted to the selected helper nodes, so the recovery proof in~\cite{previous-paper} failed. In this paper, we give a graph construction for general $d$ by causally selecting the helper nodes and the indices of the symbols to be read. We further introduce static configurations to prove that the resulting graph satisfies the recovery linking condition. The full linear representation theorem in~\cite{previous-paper} extends to the construction in this paper and gives a code over a sufficiently large finite field. However, maintaining the recovery property through subsequent repairs requires only a subset of the rank conditions imposed by a full linear representation. We therefore give a new linear representation method based on rank requirements and obtain an improved explicit sufficient field-size bound.

Specifically, for integer parameters $1\leq k\leq d\leq n-1$ and $d-k+1\leq\alpha\leq d$, we construct access-optimal HBT functional-repair regenerating codes with $\beta=1$ and file size $B=\sum_{j=0}^{k-1}\min\{\alpha,d-j\}$. We prove that the classical cut-set bound is the upper bound on the file size of functional-repair codes using the helper-selection rule in this paper. Our construction attains this bound at all corner points of the storage-bandwidth tradeoff curve and is therefore optimal. The constructed codes support an unbounded number of repairs over a fixed finite field with bounded memory. The new linear representation improves the sufficient field-size bound, reducing it from $\Theta(n^{B-1})$ to $\Theta(n^{k-1})$ for fixed $k,d,\alpha$ with $k\geq2$ and $B>k$. When $k/n\to R\in(0,1)$, the logarithms of the sufficient field-size bounds for the full and new linear representations are $\Theta(n\alpha)$ and $\Theta\!\bigl(n\log(\alpha+1)\bigr)$, respectively, for all $d$ and $\alpha$.

We have further formalized the proof of the code-construction theorem in Lean~4. The formalization includes the proof of the recovery linking condition for the graph construction and the proof that the resulting codes maintain the recovery property through arbitrary sequences of repairs over the fixed finite field satisfying the given field-size bound.

The remainder of this paper is organized as follows. Section~\ref{sec:pre} recalls the signal-flow-graph framework and formulates the recovery linking condition. In Section~\ref{sec: recency}, we state the main theorem and give the recency construction of the signal-flow graph. In Section~\ref{sec:static_configurations}, we prove that the resulting graph satisfies the recovery linking condition. Section~\ref{sec:rank_requirements} gives the linear representation based on rank requirements together with the corresponding field-size bound, and completes the proof of the main theorem. We extend the full linear representation of~\cite{previous-paper} in Appendix~\ref{app:full_representation} and give the field-size bound as the baseline for comparison. Finally, Appendix~\ref{app:lean} describes the Lean formalization.

\section{Preliminaries and Construction Framework}
\label{sec:pre}

We recall the signal-flow-graph and gammoid framework introduced in \cite{previous-paper}, and formulate it for repair using a selected set of $d$ surviving nodes.  

For a nonnegative integer $a$, write $[a]=\{1,\ldots,a\}$, with $[0]=\varnothing$.

Consider a data file consisting of $B$ symbols encoded across $n$ storage nodes, each storing $\alpha$ symbols. We construct linear functional-repair codes with integer parameters $1\leq k\leq d\leq n-1$ and $d-k+1\leq\alpha\leq d$. During a repair, each of the $d$ selected surviving nodes transmits one symbol ($\beta=1$). The file size is
\begin{equation}\label{file_size}
B=\sum_{j=0}^{k-1}\min\{\alpha,d-j\}.
\end{equation}
The data file must be recoverable from any $k$ nodes in every system state. We call this requirement the \emph{$(n,k)$ recovery property}. 

Let $\FF{q}$ be a finite field, where $q$ is a prime power, and let $\mathbf m=(Q_1,\ldots,Q_B)\in\FF{q}^B$ denote the data file. For $t\geq0$, we call the system state after $t$ repairs \emph{stage $t$}, with stage $0$ referring to the initialized state. At stage $t$, let $S_t(i,j)$ denote the $j$-th symbol stored in node $i$, where $i\in[n]$ and $j\in[\alpha]$. Since the encoding is linear, we write $S_t(i,j)=\mathbf m\cdot\be_t(i,j)$, where $\be_t(i,j)\in\FF{q}^B$ is the \emph{global encoding vector} of $S_t(i,j)$. 

We use the indexed collection of global encoding vectors to represent the system state. For a set $\mathbf K\subseteq[n]$ with $|\mathbf K|=k$, the data file $\mathbf{m}$ can be recovered from the symbols stored in these nodes if and only if the corresponding vectors $\be_t(i,j)$ with $i\in\mathbf K$, $j\in[\alpha]$ span the whole vector space $\FF{q}^B$. Therefore, the $(n,k)$ recovery property holds when this condition is satisfied for every such $\mathbf K$.

Let $F_t\in[n]$ denote the \emph{failed node} during the transition from stage $t$ to stage $t+1$. For this repair, we select a \emph{helper set} $\sH_t\subseteq[n]\setminus\{F_t\}$ of size $d$. For each helper node $i\in\sH_t$, we use a \emph{choice function} $p_t(i)\in[\alpha]$ to select the coordinate of the symbol to be transmitted. The helper selection and the choice functions must be causal and should require only a bounded amount of memory, even as the number of repairs grows. Each helper node $i$ reads and directly transmits $S_t(i,p_t(i))$ to the newcomer without performing any computation. The newcomer forms its stored symbols as linear combinations of the $d$ received symbols, and the corresponding global encoding vectors therefore satisfy
\begin{equation}
\be_{t+1}(F_t,j)=\sum_{i\in\sH_t}b_t(i,j)\be_t(i,p_t(i)),
\label{eq:transfer1}
\end{equation}
for every $j\in[\alpha]$, where $b_t(i,j)\in\FF{q}$ are the \emph{local encoding coefficients}.

The content of each surviving node remains unchanged, so
\begin{equation}
S_{t+1}(i,j)=S_t(i,j), \qquad
\be_{t+1}(i,j)=\be_t(i,j),
\label{eq:transfer2}
\end{equation}
for $i\neq F_t$ and $j\in[\alpha]$. 

The repair shown above is help-by-transfer.

We represent the initialization and repair operations by a directed graph, called a \emph{signal-flow graph}, whose vertices are grouped by stage. For each $t\geq0$, let $\sV_t=\{v_t(i,j):i\in[n],\ j\in[\alpha]\}$ be the vertex set at stage $t$, where $v_t(i,j)$ corresponds to the global encoding vector $\be_t(i,j)$. The auxiliary stage $-1$ contains a set $\sV_{-1}$ of $B$ source vertices corresponding to the $B$ standard basis vectors of $\FF{q}^B$ and represents the data file.

Given a failure sequence and the corresponding helper sets and choice-function values, let $G=(\sV,\sE)$ be the directed graph, where the vertex set $\sV$ is the union of the vertex sets at stage $-1$ and every $t\geq 0$. The edge set is given below.

\begin{enumerate}
\item For initialization, draw an edge from each source vertex to every vertex $v_0(i,j)\in\sV_0$.

\item For each integer $t\geq0$, \emph{carry-forward edges} connect $v_t(i,j)$ to $v_{t+1}(i,j)$ for $i\in[n]\setminus\{F_t\}$ and $j\in[\alpha]$, which correspond to ~\eqref{eq:transfer2}.

\item For each integer $t\geq0$, each helper node $i\in\sH_t$, and each $j\in[\alpha]$, we draw an edge from $v_t(i,p_t(i))$ to $v_{t+1}(F_t,j)$. These edges are called \emph{repair edges}, and show the update of the global encoding vectors in the newcomer as in ~\eqref{eq:transfer1}.
\end{enumerate}

Since node failures can continue indefinitely, we consider an infinite signal-flow graph. For finite $N\geq1$, the subgraph induced by stages $-1,0,1,\ldots,N$ suffices to analyze the repair from stage $N-1$ to stage $N$. We refer to this subgraph as the \emph{signal-flow graph truncated to stage $N$}. At $N=0$, the truncated graph represents the system at initialization, while at $N=\infty$ it is the full infinite signal-flow graph.

A directed path is a finite sequence of distinct vertices, with a directed edge from each vertex to the next. The first and last vertices of the path are called its \emph{initial vertex} and \emph{terminal vertex}, respectively. For finite vertex sets $\mathcal A$ and $\mathcal B$ in a directed graph, a \emph{linking of $\mathcal A$ into $\mathcal B$} is a collection of mutually vertex-disjoint directed paths whose initial vertices form $\mathcal A$ and whose terminal vertices form a subset of $\mathcal B$. Moreover, if the terminal vertices form $\mathcal B$ exactly, we say that it is a \emph{linking of $\mathcal{A}$ onto $\mathcal{B}$}. In the remainder of this paper, we consider linkings in the graph obtained by reversing every edge of the signal-flow graph, so that paths run from later stages toward the source vertices.

Fix a ground set of vertices in a truncated reversed signal-flow graph. The subsets that can be linked into $\sV_{-1}$ form the independent sets of a \emph{gammoid}. Thus, the gammoid rank of a vertex set is the maximum number of its vertices that can be linked into $\sV_{-1}$. In a linear representation of the gammoid, the encoding vectors indexed by each vertex set have rank equal to its gammoid rank.

The $(n,k)$ recovery property requires the encoding vectors stored in any $k$ nodes to have rank $B$. The corresponding graph condition requires the vertices on these nodes to have gammoid rank $B$, which we state in terms of linkings below.

\begin{definition}
For each stage $t\geq0$, the signal-flow graph satisfies the \emph{recovery linking condition} at stage $t$ if, for every $\mathbf K\subseteq[n]$ with $|\mathbf K|=k$, the set
\[
\{v_t(i,j):i\in\mathbf K,\ j\in[\alpha]\}
\]
contains a subset of size $B$ that can be linked onto $\sV_{-1}$. We say that the signal-flow graph satisfies the recovery linking condition if this holds at every stage.
\end{definition}

If the signal-flow graph satisfies the recovery linking condition, the full linear representation in Theorem~\ref{thm: linear_repre} gives rank $B$ to the encoding vectors stored in any $k$ nodes at every stage. We next give a rule for choosing the helper nodes and their transmitted coordinates so that the resulting graph satisfies the recovery linking condition for every failure sequence.

\section{The Recency Construction and Its Properties} \label{sec: recency}

The following theorem states the main result of this paper. We present the construction of the signal-flow graph and its basic properties in this section, and give the full proof of the theorem at the end of Section~\ref{sec:rank_requirements}.

\begin{theorem}
For the parameters specified above, let $\FF{q}$ satisfy
\begin{equation}
q\ge\max\left\{n\alpha,\,
\alpha!(\alpha+1)^d\sum_{j=0}^{k-1}\binom{n-d-1}{j}\right\}.
\label{eq:rank_field_size}
\end{equation}
There exists a linear functional-repair regenerating code over $\FF{q}$  with helper sets and choice functions specified in Construction~\ref{cons: SFG} attains the cut-set bound, covering all corner points of the storage-bandwidth tradeoff curve. For every infinite failure sequence, the code satisfies the $(n,k)$ recovery property at every stage, and each repair is help-by-transfer and access-optimal. The entire code construction is causal and requires only bounded memory.
\label{thm: main}
\end{theorem}

Our construction requires the choice function to take the same value for all helper nodes at a given stage, and we impose a condition on the correspondence between failed nodes and the choice values over stage intervals. These requirements are specified in the following definitions.

\begin{definition}[Uniform-choice condition] \label{def: uniform_choice}
A signal-flow graph satisfies the \emph{uniform-choice condition} if, at each stage $s$, there exists a value $p_s\in[\alpha]$ such that $$p_s(i)=p_s\qquad \forall i\in\sH_s.$$
We call $p_s$ the \emph{uniform-choice value} at stage $s$.
\end{definition}

\begin{definition}[Failure and choice sets on a stage interval]
For stages $0\leq a,b$, define
\[\sF{a,b}\triangleq\{F_m\mid a\leq m\leq b\},\qquad \sP{a,b}\triangleq\{p_m\mid a\leq m\leq b\}.\]
In particular, both $\sF{a,b}$ and $\sP{a,b}$ are empty when $a>b$.
\end{definition}

\begin{definition}[Uniform admissibility]
A signal-flow graph is \emph{uniformly admissible} if the uniform-choice condition holds and, for every $0\leq a\leq b$ satisfying $|\sF{a,b}|\leq\alpha$,
\[p_a=p_b\quad\Longleftrightarrow\quad F_a=F_b.\]
\end{definition}

To specify the helper sets, we first define the recency order.

\begin{definition}[Recency order and rank]
Fix an arbitrary strict total order $\prec_{-1}$ on $[n]$. For each stage $s\geq 0$, recursively define $\prec_s$ to be the unique strict total order on $[n]$ satisfying $$F_s\prec_s i \qquad \forall i\in[n]\setminus\{F_s\},$$ and $$i\prec_s j \iff i\prec_{s-1}j \qquad \forall i,j\in[n]\setminus \{F_s\}\text{ and } i\neq j.$$
We call $\prec_s$ the \emph{recency order} at stage $s$.

For every $i\in[n]$, define the \emph{recency rank} of node $i$ under $\prec_s$ by
\[\tau_s(i)\triangleq|\{j\in[n]\mid j\prec_s i\}|.\]
\label{def: recency}
In particular, $\tau_s(F_s)=0$ holds at every stage $s\geq 0$.
\end{definition}

The following construction is based on the recency order.

\begin{construction}
    \label{cons: SFG}
Initially, fix an arbitrary recency order $\prec_{-1}$ and map the labels in $[\alpha]$ bijectively to the first $\alpha$ nodes under $\prec_{-1}$. Denote this map by $g_{-1}: [\alpha]\rightarrow [n]$. Then $g_{-1}$ is injective, and $\operatorname{im}(g_{-1})=\{i\in[n]\mid \tau_{-1}(i)\leq \alpha-1\}$.

For any stage $s\geq 0$, suppose that the recency order $\prec_{s-1}$ and the injective map $g_{s-1}:[\alpha]\rightarrow[n]$ are given. We first update $\prec_s$ from $\prec_{s-1}$ according to Definition~\ref{def: recency}, and define $g_s$ as follows. 

\begin{enumerate}
    \item If $F_s\in\operatorname{im}(g_{s-1})$, let $j_s\in[\alpha]$ be the unique label satisfying $g_{s-1}(j_s)=F_s$, and leave the map unchanged, that is, $$g_s(j)=g_{s-1}(j),\quad \forall j\in[\alpha].$$
    \item  If $F_s\notin\operatorname{im}(g_{s-1})$, let $u_s$ be the last node of $\operatorname{im}(g_{s-1})$ in the order $\prec_{s-1}$ and let $j_s$ be the unique label satisfying $g_{s-1}(j_s)=u_s$. 
    
    We define $g_s$ by transferring the label $j_s$ to node $F_s$, so that $$g_s(j_s)=F_s, g_s(j)=g_{s-1}(j), \forall j\in[\alpha]\setminus\{j_s\}.$$
\end{enumerate}
In either case, $g_s$ remains injective.

After updating $\prec_s$ and $g_s$, we set $$\sH_s\triangleq\{i\in[n]\mid \tau_s(i)\in [d]\},$$and $$p_s=j_s.$$
\end{construction}

\begin{example}
    Let $n=4,\alpha=d=2$. Fix the initial recency order $1\prec_{-1}2\prec_{-1}3\prec_{-1}4$ and the initial map given by $g_{-1}(1)=1,g_{-1}(2)=2$. Let $F_0=3, F_1=1$. 

    At stage $0$, $F_0\notin \operatorname{im}(g_{-1})$. Note that node $2$ is the last node in $\operatorname{im}(g_{-1})$ under $\prec_{-1}$. Let $p_0=j_0=2$, and update the labeling map as $g_0(1)=1,g_0(2)=3$. The recency order at stage $0$ is given by $3\prec_0 1\prec_0 2\prec_0 4$. It follows that the set of helper nodes is $\sH_0=\{1,2\}$.

    At stage $1$, $F_1\in\operatorname{im}(g_0)$ and $g_0(1)=F_1=1$. Therefore, the construction sets $p_1=1$ and $g_1=g_0$. The updated recency order is $1\prec_1 3\prec_1 2\prec_1 4$, and $\sH_1=\{3,2\}$.
\end{example}
    
The above construction is causal and requires only bounded memory. Given the recency order $\prec_{s-1}$ and the map $g_{s-1}$, the failed node $F_s$ uniquely determines the updated order $\prec_s$, the map $g_s$, the helper set $\sH_s$, and the choice value $p_s$. Moreover, the construction maintains only the recency order and the map, whose sizes are independent of the number of repairs.

We next establish three basic properties of the recency order and the labeling map, and prove that the signal-flow graph generated by Construction~\ref{cons: SFG} is uniformly admissible.

\begin{lemma}
\label{lem: recency_count}
For any stage $s$ and node $i\in\sF{0,s}$, let $0\leq m\leq s$ be the largest stage satisfying $F_m=i$. Then $\tau_s(i)=|\sF{m+1,s}|$.
\end{lemma}

\begin{proof}
If $i=F_s$, then $\tau_s(i)=0=|\sF{s+1,s}|$ by definition. 

Suppose $i\neq F_s$, so that $m<s$. Since $F_m=i$, the definition of $\prec_m$ gives $i\prec_m j$ for every $j\neq i$. For every $m<r\leq s$, the maximality of $m$ gives $F_r\neq i$. Under $\prec_r$, node $F_r$ precedes $i$, while the relative order of $i$ and every node other than $F_r$ remains unchanged. Therefore,
\[
\{j\in[n]\mid j\prec_r i\}
=\{j\in[n]\mid j\prec_{r-1}i\}\cup\{F_r\}.
\]
Starting with the empty set of predecessors under $\prec_m$ and applying this identity successively yields
\[\{j\in[n]\mid j\prec_s i\}=\sF{m+1,s}.\]
Taking cardinalities proves that $\tau_s(i)=|\sF{m+1,s}|$.
\end{proof}

\begin{lemma}
For any $s\geq 0$ and $i\neq F_s$, $$\tau_s(i)=
\left\{\begin{aligned}
    &\tau_{s-1}(i) & \text{if  }F_s\prec_{s-1} i,\\
    &\tau_{s-1}(i)+1 & \text{if }i\prec_{s-1} F_s.
\end{aligned}\right.$$

It follows that for any $-1\leq a<b$ and $i\in[n]$, if $i\notin \sF{a+1,b}$, then $\tau_a(i)\leq \tau_b(i)$.
\label{lem: recency_monotonicity}
\end{lemma}

\begin{proof}
Since $\prec_{s-1}$ is a strict total order and $i\neq F_s$, either $F_s\prec_{s-1} i$ or $i\prec_{s-1} F_s$. By the definition of $\prec_s$, $F_s\prec_s i$, and $j\prec_s i$ if and only if $j\prec_{s-1} i$ for every $j\in[n]\setminus\{i,F_s\}$.

Therefore
$$\{j\in[n]\mid j\prec_s i\}=
\left\{\begin{aligned}
    &\{j\in[n]\mid j\prec_{s-1} i\}& \text{if }F_s\prec_{s-1} i,\\
    &\{j\in[n]\mid j\prec_{s-1} i\}\cup\{F_s\}&\text{if }i\prec_{s-1} F_s, 
\end{aligned}\right.$$
which proves the first assertion.

Since $i\notin\sF{a+1,b}$, we have $i\neq F_s$ for every $s=a+1,\ldots,b$. Applying the preceding one-stage formula successively yields $\tau_a(i)\leq \tau_b(i)$.
\end{proof}

\begin{lemma}
    \label{lem: image_g}
    For each $s\geq -1$, define $$R_s\triangleq \{i\in[n]\mid \tau_s(i)\leq \alpha-1\}.$$
    The map $g_s$ satisfies $\operatorname{im}(g_s)=R_s$. It follows that $g_s$ is a bijection from $[\alpha]$ onto $R_s$.
\end{lemma}

\begin{proof}
    We use induction on $s$. The initialization gives a bijection from $[\alpha]$ onto $R_{-1}$.

    Assume that $\operatorname{im}(g_{s-1})=R_{s-1}$ for some $s\geq 0$.
    \begin{enumerate}
        \item Suppose $F_s\in R_{s-1}$. Since $\tau_s(F_s)=0$, we have $F_s\in R_s$. By Lemma \ref{lem: recency_monotonicity}, for any $i\in R_{s-1}\setminus\{F_s\}$, if $i\prec_{s-1}F_s$, then $$\tau_s(i)=\tau_{s-1}(i)+1\leq \tau_{s-1}(F_s)\leq \alpha-1.$$ Otherwise, $F_s\prec_{s-1} i$, then $$\tau_s(i)=\tau_{s-1}(i)\leq \alpha-1.$$ It follows that every node in $R_{s-1}$ remains in $R_s$. Consequently, $R_s=R_{s-1}$ since the two sets have the same cardinality.

        By the construction, the labeling map is unchanged and thus $\operatorname{im}(g_s)=R_s$.

        \item Suppose $F_s\notin R_{s-1}$. Let $u_s$ be the last node in $R_{s-1}$ under $\prec_{s-1}$. The induction hypothesis then implies that $\tau_{s-1}(u_s)=\alpha-1$. For every node $i\in R_{s-1}\setminus \{u_s\}$, we have $i\prec_{s-1} F_s$ and $$\tau_s(i)=\tau_{s-1}(i)+1\leq \alpha-1,$$ by Lemma \ref{lem: recency_monotonicity}. Since $\tau_s(F_s)=0$ and $|R_s|=|R_{s-1}|=\alpha$, it follows that $R_s=R_{s-1}\setminus\{u_s\}\cup \{F_s\}$.

        The label transfer replaces $u_s$ with $F_s$ in the image of $g_{s-1}$. It follows that $\operatorname{im}(g_s)=R_s$.
    \end{enumerate}
\end{proof}

\begin{theorem}[Uniform admissibility]
For every failure sequence, every finite truncation of the signal-flow graph generated by Construction \ref{cons: SFG} is uniformly admissible.
\label{thm:uniform_generator}
\end{theorem}

\begin{proof}
Fix arbitrary $0\leq a\leq b$ with $|\sF{a,b}|\leq \alpha$. For any $c\in[a,b]$, let $m$ be the largest stage in $[a,c]$ satisfying $F_m=F_a$, which implies $F_a\notin \sF{m+1,c}$. By Lemma \ref{lem: recency_count}, $$\tau_c(F_a)=|\sF{m+1,c}|\leq |\sF{a,b}|-1\leq \alpha-1.$$
Consequently, $F_a\in R_c$ for every $c\in[a,b]$. 

The label $p_a$ mapped to $F_a$ at stage $a$ is therefore unchanged in the interval $[a,b]$, so $g_b(p_a)=F_a$. Together with $g_b(p_b)=F_b$ and the injectivity of $g_b$, this gives $$p_a=p_b \iff F_a=F_b,$$ as required for uniform admissibility.
\end{proof}

We next consider uniformly admissible signal-flow graphs generated by Construction~\ref{cons: SFG} and truncated at stage $N$.

\begin{definition}[$F$-pairs and $p$-pairs]
For each stage $0\leq s<N$, let $\pi_s$ denote the first subsequent stage at which the failed node is $F_s$, and let $\sigma_s$ denote the first subsequent stage at which the uniform-choice value equals $p_s$. We set $\pi_s$ or $\sigma_s$ to the boundary value $N$ if the corresponding stage does not exist. 

Specifically, we have
$$
\pi_s=\min\bigl(\{t:s<t<N,\ F_t=F_s\}\cup\{N\}\bigr),
\qquad
\sigma_s=\min\bigl(\{t:s<t<N,\ p_t=p_s\}\cup\{N\}\bigr).
$$

If $\pi_s\neq N$, we call stage $s$ \emph{$F$-extendable} and $(s,\pi_s)$ the \emph{$F$-pair} generated by stage $s$. Otherwise we call stage $s$ \emph{$F$-terminal}. Similarly, we call stage $s$ \emph{$p$-extendable} and $(s,\sigma_s)$ the \emph{$p$-pair} generated by stage $s$ if $\sigma_s\neq N$, and stage $s$ is \emph{$p$-terminal} otherwise.
\end{definition}

We next establish relations and bounds for distinct failed nodes and choice values on stage intervals under uniform admissibility.

\begin{lemma}
For any two stages $a,b$ satisfying $|\sF{a,b}|\leq\alpha$, we have $ |\sP{a,b}|=|\sF{a,b}|$.
\label{lem: distinct_choice_uniform}
\end{lemma}

\begin{proof}
The claim is immediate for $a\geq b$. For $a<b$, fix arbitrary $m,m'\in[a,b]$ with $m<m'$. Since $|\sF{m,m'}|\leq|\sF{a,b}|\leq\alpha$, uniform admissibility gives that $p_m=p_{m'}$ if and only if $F_m=F_{m'}$. Thus the distinct failed nodes on $[a,b]$ correspond bijectively to the distinct choice values, giving $|\sF{a,b}|=|\sP{a,b}|$.
\end{proof}

\begin{lemma}
Let $(s,\sigma_s)$ be a $p$-pair. Then neither $F_s$ nor $F_{\sigma_s}$ belongs to $\sF{s+1,\sigma_s-1}$, and
\[|\sF{s,\sigma_s-1}|=|\sF{s+1,\sigma_s}|\leq\alpha.\]
\label{lem: p_pair_length}
\end{lemma}

\begin{proof}
Suppose for contradiction that $|\sF{s,\sigma_s-1}|>\alpha$, and let $s<t<\sigma_s$ be the first stage such that $|\sF{s,t}|=\alpha+1$. The choice of stage $t$ implies that $F_t\notin\sF{s,t-1}$ and $|\sF{s,t-1}|=\alpha$.

If $F_m=F_s$ for some $s<m<t$, then $|\sF{s,m}|\leq\alpha$, and uniform admissibility gives $p_m=p_s$, contradicting the definition of $\sigma_s$. Therefore, $F_s\notin\sF{s+1,t-1}$. Together with $|\sF{s,t-1}|=\alpha$, it follows that $|\sF{s+1,t-1}|=\alpha-1$. Lemma~\ref{lem: distinct_choice_uniform} then gives $|\sP{s+1,t-1}|=\alpha-1$. 

By the definition of $\sigma_s$, we have $p_s\notin\sP{s+1,t-1}$. The relations $|\sF{s+1,t-1}|=\alpha-1$ and $F_t\notin\sF{s+1,t-1}$ give $|\sF{s+1,t}|=\alpha$. For every $s<m<t$, uniform admissibility then gives $p_m\neq p_t$ since $F_m\neq F_t$. It follows that $p_t\notin\sP{s+1,t-1}$. Thus both $p_s$ and $p_t$ belong to the set $[\alpha]\setminus\sP{s+1,t-1}$, which contains one element and implies that $p_s=p_t$. This contradicts the definition of $\sigma_s$ and proves $|\sF{s,\sigma_s-1}|\leq\alpha$.

It remains to show that $F_s,F_{\sigma_s}\notin\sF{s+1,\sigma_s-1}$. Suppose $F_m=F_s$ for some $s<m<\sigma_s$. We have $|\sF{s,m}|\leq\alpha$, and uniform admissibility gives $p_m=p_s$, contradicting the definition of $\sigma_s$. Therefore, $F_s\notin\sF{s+1,\sigma_s-1}$, and consequently $|\sF{s+1,\sigma_s-1}|\leq\alpha-1$.

If $F_m=F_{\sigma_s}$ for some $s<m<\sigma_s$, then
\[|\sF{m,\sigma_s}|=|\sF{m,\sigma_s-1}|\leq|\sF{s+1,\sigma_s-1}|\leq\alpha-1.\]
Uniform admissibility on interval $[m,\sigma_s]$ therefore gives $p_m=p_{\sigma_s}=p_s$, contradicting the definition of $\sigma_s$. Therefore, $F_{\sigma_s}\notin\sF{s+1,\sigma_s-1}$.

Combining these two facts gives
\[|\sF{s,\sigma_s-1}|=|\sF{s+1,\sigma_s-1}|+1=|\sF{s+1,\sigma_s}|\leq \alpha,\]
which completes the proof.
\end{proof}

\begin{coro}
Let $(s,\sigma_s)$ be a $p$-pair. Then either $\pi_s=\sigma_s$ and $|\sF{s,\sigma_s}|\leq \alpha$, or $\pi_s>\sigma_s$ and $|\sF{s,\sigma_s}|=\alpha+1$.
\label{coro: p_pair_max}
\end{coro}

\begin{proof}
    By Lemma \ref{lem: p_pair_length}, $F_s\notin\sF{s+1,\sigma_s-1}$. The definition of $\pi_s$ therefore gives $\pi_s\geq \sigma_s$.

    If $\pi_s=\sigma_s$, we have $F_{\sigma_s}=F_s$. By Lemma~\ref{lem: p_pair_length} it follows that
    $$|\sF{s,\sigma_s}|=|\sF{s,\sigma_s-1}|\leq\alpha.$$

    Suppose instead that $\pi_s>\sigma_s$. Including stage $\sigma_s$ adds at most one distinct failed node to $\sF{s,\sigma_s-1}$. Therefore,
    $$|\sF{s,\sigma_s}|\leq|\sF{s,\sigma_s-1}|+1\leq\alpha+1.$$
    
    If $|\sF{s,\sigma_s}|\leq\alpha$, uniform admissibility and the definition of $\sigma_s$ together give $F_{\sigma_s}=F_s$, contradicting $\pi_s>\sigma_s$. Therefore, $|\sF{s,\sigma_s}|>\alpha$. The two bounds then yield $|\sF{s,\sigma_s}|=\alpha+1$.
\end{proof}

We next apply these interval bounds to the helper selection prescribed by Construction~\ref{cons: SFG}.

\begin{lemma}
For every $p$-pair $(s,\sigma_s)$, we have $\sF{s,\sigma_s}\setminus\{F_{\sigma_s}\}\subseteq \sH_{\sigma_s}$.
\label{lem: non-helper}
\end{lemma}

\begin{proof}
Fix an arbitrary node $i\in\sF{s,\sigma_s}\setminus\{F_{\sigma_s}\}$, and let $s\leq m<\sigma_s$ be the largest stage satisfying $F_m=i$. By Lemma \ref{lem: recency_count} and Corollary~\ref{coro: p_pair_max}, $$1\leq \tau_{\sigma_s}(i)=|\sF{m+1,\sigma_s}|\leq|\sF{s+1,\sigma_s}|\leq\alpha\leq d.$$
Therefore, $i\in\sH_{\sigma_s}$ by the recency-based rule for selecting helper sets in Construction \ref{cons: SFG}.
\end{proof}

 At the end of this section, we show that the classical cut-set bound also holds for recency construction to establish optimality under the helper-selection rule in Construction~\ref{cons: SFG}.

\begin{lemma}
\label{lem:recency_converse}
Suppose a functional-repair code over $\FF{q}$ uses the helper sets specified in Construction~\ref{cons: SFG}, stores at most $\alpha$ symbols in each node, and downloads at most $\beta$ symbols from each helper node during a repair. If the code maintains the $(n,k)$ recovery property under every failure sequence, then its file size $M$ satisfies
\begin{equation}
M\leq\sum_{j=0}^{k-1}\min\{\alpha,(d-j)\beta\}.
\label{eq:recency_converse}
\end{equation}
\end{lemma}

\begin{proof}
Let $\mathbf m$ be uniformly distributed over $\FF{q}^M$, and let $H$ denote entropy with logarithms to base $q$. It follows that $H(\mathbf m)=M$. Consider a failure sequence whose first $k$ failed nodes $i_1,\ldots,i_k$ are distinct, and let $W_j$ denote the content of node $i_j$ after its repair. Since these nodes do not fail again during the first $k$ repairs, their contents at stage $k$ are $W_1,\ldots,W_k$.

At the repair of node $i_j$, the nodes $i_1,\ldots,i_{j-1}$ precede every other surviving node in the recency order. Since $j-1<k\leq d$, all of them belong to the helper set. Given $W_1,\ldots,W_{j-1}$, their transmitted symbols are determined. The remaining $d-j+1$ helper nodes transmit at most $(d-j+1)\beta$ symbols in total, and the newcomer stores at most $\alpha$ symbols. Therefore,
\[
H(W_j\mid W_1,\ldots,W_{j-1})\leq\min\{\alpha,(d-j+1)\beta\}.
\]
The file can be recovered from nodes $i_1,\ldots,i_k$ at stage $k$. Hence
\[
M=H(\mathbf m)\leq H(W_1,\ldots,W_k)
=\sum_{j=1}^k H(W_j\mid W_1,\ldots,W_{j-1})
\leq\sum_{j=0}^{k-1}\min\{\alpha,(d-j)\beta\}.
\]
\end{proof}

\section{Static Configurations for Recovery Linking}
\label{sec:static_configurations}

In this section, we introduce static configurations that specify candidate helper sets at each stage, and prove that the signal-flow graph generated by Construction~\ref{cons: SFG} satisfies the recovery linking condition. 

We first recall the active-vertex construction of~\cite{previous-paper}.

\begin{definition}[Active vertices]
Fix a finite truncation at stage $N\geq0$ and a terminal set $\mV{N}\subseteq\sV_N$. Starting from $\mV{N}$, we construct the active-vertex sets backward through stages $N-1,\ldots,0$.

At each stage $s$, given $\mV{s+1}$, define the \emph{failed-vertex set}
\[
\mathcal D_s
=
\mV{s+1}\cap
\{v_{s+1}(F_s,j):j\in[\alpha]\}
\]
and the set of \emph{available helper nodes}
\[
\mathbf N_s
=
\{i\in\sH_s:
v_{s+1}(i,p_s(i))\notin\mV{s+1}\}.
\]
We construct $\mV{s}$ in two parts:

\begin{enumerate}
\item For every $v_{s+1}(i,j)\in\mV{s+1}\setminus\mathcal D_s$, include $v_s(i,j)$ in $\mV{s}$ and link $v_{s+1}(i,j)$ to $v_s(i,j)$ along the reversed carry-forward edge.

\item Select at most $\min\{|\mathcal D_s|,|\mathbf N_s|\}$ nodes from $\mathbf N_s$. For each selected node $i$, include $v_s(i,p_s(i))$ in $\mV{s}$. Choose an equal number of vertices from $\mathcal D_s$ and link them bijectively onto these vertices $v_s(i,p_s(i))$ along the reversed repair edges.
\end{enumerate}

The vertices included in these two parts form $\mV{s}$. The sets $\mV{s}$, for $0\leq s\leq N$, are called the \emph{active-vertex sets}.
\end{definition}

\begin{lemma}
\label{lem:backward_linking}
If $|\mV{0}|\geq B$, then $\mV{N}$ contains a subset of size $B$ that can be linked onto $\sV_{-1}$.
\end{lemma}

\begin{proof}
At each stage $0\leq s<N$, the carry-forward part links each $v_{s+1}(i,j)\in\mV{s+1}\setminus\mathcal D_s$ to $v_s(i,j)$, and the repair part links distinct selected vertices of $\mathcal D_s$ bijectively onto the vertices $v_s(i,p_s(i))$ of distinct selected helper nodes. Each part consists of vertex-disjoint one-edge paths, and the two parts have disjoint initial vertex sets and disjoint terminal vertex sets by the definition. These paths therefore form a linking of a subset of $\mV{s+1}$ onto $\mV{s}$.

Choose $B$ distinct vertices in $\mV{0}$. Combining the paths between consecutive stages gives $B$ vertex-disjoint paths from $\mV{N}$ to the chosen vertices. The reversed initialization edges extend these paths to distinct vertices of stage $-1$ and therefore form a linking onto $\sV_{-1}$.
\end{proof}

We now apply the active-vertex mechanism to the signal-flow graph generated by Construction~\ref{cons: SFG}. Since the recovery linking condition at stage $0$ follows directly from the initialization edges and $B\leq k\alpha$, fix an arbitrary finite truncation at stage $N\geq1$ and an arbitrary node set $\mathbf K\subseteq[n]$ of size $k$. 

\begin{definition}
    An $F$-terminal stage $s$ is called \emph{$\mathbf K$-terminal} if $F_s\in\mathbf K$. For every $0\leq s\leq N$, define $$\mathbf T_s\triangleq\mathbf K\setminus\sF{s,N-1},$$
    where $\sF{N,N-1}=\varnothing$. In particular, $\mathbf T_0$ consists of the nodes in $\mathbf K$ that do not occur in the truncated failure sequence, and $\mathbf T_N=\mathbf K$. 
\end{definition}

We first choose a terminal set $\mV{N}$ of size $B$. Specifically, for each $i\in\mathbf K$, define $$q(i)\triangleq\min\bigl\{d-|\{w\in\mathbf K\mid i\prec_{N-1}w\}|,\alpha\bigr\},$$ and let
\begin{equation}
    \mV{N}\triangleq\{v_N(i,j)\mid i\in\mathbf K,\ j\in[q(i)]\}.\label{eq: terminal}
\end{equation}
\begin{lemma}[Cardinality of the terminal active set]
\label{lem:terminal_active_set}
The terminal active-vertex set in \eqref{eq: terminal} satisfies $|\mV{N}|=B$.
\end{lemma}

\begin{proof}
We list the nodes in $\mathbf{K}$ as $i_1\prec_{N-1}\dots \prec_{N-1} i_k$ under the final recency order. Since for each $1\leq t\leq k$, exactly $k-t$ nodes of $\mathbf{K}$ follow $i_t$, the definition gives $q(i_t)=\min\{d-k+t,\alpha\}$ and therefore
$$|\mV{N}|=\sum_{t=1}^k \min\{d-k+t,\alpha\}=B.$$
\end{proof}

To maintain $B$ active vertices throughout the backward construction, we must choose $|\mathcal D_s|$ available helper nodes at each stage $s$. Since all helper nodes use the same coordinate $p_s$, a set $C_s$ of candidate helper nodes specifies the candidate vertices $\{v_s(i,p_s):i\in C_s\}$. We therefore give the following definition.

\begin{definition}
\label{def:static_configuration}
A \emph{configuration} is a family of node sets $\mathbf C=(C_s)_{0\leq s<N}$ such that $C_s\subseteq\sH_s$ for every stage $s$. It is called \emph{valid} if the following conditions hold:
\begin{enumerate}
\item $C_s\cap\mathbf T_{s+1}=\varnothing$ for every $0\leq s<N$.
\item For every node $i\in[n]$ and stages $0\leq a<b<N$ with $p_a=p_b$, $i\in C_a\cap C_b$ only if $i\in\sF{a+1,b-1}$.
\end{enumerate}
\end{definition}

\begin{definition}
\label{def:demand_margin}
Given a configuration $\mathbf C$, define the \emph{demand set} at stage $s$ as the following set of indices,
$$J_s\triangleq\left\{
\begin{aligned}
&[q(F_s)],&\text{if $s$ is $\mathbf K$-terminal},\\
&\{p_m\mid s<m<\pi_s,\ F_s\in C_m\},&\text{otherwise}.
\end{aligned}\right.$$
The \emph{margin} at stage $s$ is defined by
$$\rho_s\triangleq|C_s|-|J_s|.$$

\end{definition}

For a valid configuration, $|J_s|$ will bound the number of failed active vertices in the guided backward construction. We say a backward construction starting from the terminal set $\mV{N}$ is \emph{guided by $\mathbf C$} if, at every stage $s$, its second part selects $\min\{|\mathcal D_s|,|C_s|\}$ nodes from $C_s$. The same number of vertices of $\mathcal D_s$ are then linked bijectively onto the vertices $v_s(i,p_s)$ of the selected nodes $i$.

\begin{lemma}[Realization of a valid configuration]
\label{lem:configuration_realization}
For every valid configuration $\mathbf C$, there exists a complete backward construction starting from $\mV{N}$ and guided by $\mathbf C$ that satisfies the following properties at every stage $0\leq s<N$:
\begin{enumerate}
\item $C_s\subseteq\mathbf N_s$.
\item The failed-vertex set satisfies
\[
\mathcal D_s\subseteq\{v_{s+1}(F_s,j)\mid j\in J_s\}.
\]
If $s$ is $\mathbf K$-terminal, this containment is an equality.
\end{enumerate}
\end{lemma}

\begin{proof}
Fix a valid configuration $\mathbf C$. We perform the backward construction by decreasing induction on $s$. Assume that the steps at stages $N-1,\ldots,s+1$ have been completed according to $\mathbf C$ and $\mV{s+1}$ has been constructed.

We first record an observation about the completed steps. Suppose that for $s+1\leq a<b\leq N$, $v_a(i,j)\in\mV{a}$ while $v_b(i,j)\notin\mV{b}$. Then there exists a stage $a\leq m<b$ such that $v_m(i,j)\in\mV{m}$ and $v_{m+1}(i,j)\notin\mV{m+1}$. Since $v_{m+1}(i,j)\notin\mV{m+1}$, the vertex $v_m(i,j)$ cannot belong to the first part of $\mV{m}$ and therefore must belong to the second part. It follows that $i\in C_m$ and $p_m=j$, since this step is guided by $\mathbf C$.

We now use this observation to prove that $C_s\subseteq\mathbf N_s$. For $i\in C_s\subseteq\sH_s$, it suffices to show that $v_{s+1}(i,p_s)\notin\mV{s+1}$ by the definition of $\mathbf N_s$. Suppose for contradiction that $v_{s+1}(i,p_s)\in\mV{s+1}$. Let $s<r<N$ be the first stage satisfying $F_r=i$ if such a stage exists. Otherwise, let $r=N$.

If $r<N$, $F_r=i$ implies that $\mV{r}$ does not contain a vertex of node $i$. If $r=N$, then $i\notin\sF{s+1,N-1}$. The first validity condition gives $i\notin\mathbf T_{s+1}$. Together with $i\notin\sF{s+1,N-1}$, the definition of $\mathbf T_{s+1}$ then implies $i\notin\mathbf K$.

Since $v_{s+1}(i,p_s)\in\mV{s+1}$, $v_r(i,p_s)\notin\mV{r}$ implies that $r>s+1$. The observation then gives $i\in C_m$ and $p_m=p_s$ for some stage $s+1\leq m<r$. Since $i\in C_s$, we have $i\in\sF{s+1,m-1}$ by the second validity condition, whereas the choice of $r$ gives $i\notin\sF{s+1,m-1}$. This contradiction proves that $v_{s+1}(i,p_s)\notin\mV{s+1}$, and $C_s\subseteq\mathbf N_s$ follows.

We next prove the bound on $\mathcal D_s$. Suppose that $s$ is not $\mathbf K$-terminal, and consider any $v_{s+1}(F_s,j)\in\mathcal D_s$. If $\pi_s<N$, then $\mV{\pi_s}$ contains no vertex of node $F_{\pi_s}=F_s$. Otherwise, stage $s$ is $F$-terminal but not $\mathbf K$-terminal. Therefore, $F_s\notin\mathbf K$ and the terminal set contains no vertex of node $F_s$. In either case, $v_{\pi_s}(F_s,j)\notin\mV{\pi_s}$.

Since $v_{s+1}(F_s,j)\in\mathcal D_s\subseteq\mV{s+1}$, we have $\pi_s>s+1$. By the observation, there exists a stage $s+1\leq m<\pi_s$ such that $F_s\in C_m$ and $p_m=j$. The definition of $J_s$ therefore gives $j\in J_s$, proving the required containment.

Suppose now that $s$ is $\mathbf K$-terminal. For every $s<m<N$, $F_s\neq F_m$ implies that each active vertex $v_{m+1}(F_s,j)$ is carried to stage $m$ as $v_m(F_s,j)$. Moreover, $F_s\in\mathbf T_{m+1}$ implies $F_s\notin C_m$ by the first validity condition, so the selection from $C_m$ adds no vertex of node $F_s$ to $\mV{m}$. Thus, node $F_s$ has the same active coordinate indices at stages $s+1$ and $N$. By the definition of the terminal set, these indices are exactly $[q(F_s)]=J_s$, which gives $\mathcal D_s=\{v_{s+1}(F_s,j)\mid j\in J_s\}$.

Since $C_s\subseteq\mathbf N_s$, we can choose the prescribed number of nodes from $C_s$. The vertices $v_s(i,p_s)$ of the selected nodes, together with the vertices included by the carry-forward part, form $\mV{s}$. Decreasing induction therefore gives a complete backward construction guided by $\mathbf C$ and satisfying the stated properties.
\end{proof}

We next show that if all margins are nonnegative, the guided backward construction preserves all $B$ active vertices.

\begin{coro}
\label{coro:configuration_linking}
Let $\mathbf C$ be a valid configuration satisfying $\rho_s\geq0$ for every $0\leq s<N$. Then there exists a complete backward construction guided by $\mathbf C$ such that $ |\mV{0}|=|\mV{N}|=B$.
Consequently, the terminal set $\mV{N}$ can be linked onto $\sV_{-1}$.
\end{coro}

\begin{proof}
Consider the complete backward construction given by Lemma~\ref{lem:configuration_realization}. The bound on $\mathcal D_s$ and the assumption $\rho_s\geq0$ give $$|\mathcal D_s|\leq|J_s|\leq|C_s|$$
for every $0\leq s<N$. The guided construction therefore selects $|\mathcal D_s|$ nodes from $C_s$ and links every vertex in $\mathcal D_s$ backwards. By the definition of $\mV{s}$, we have
$$|\mV{s}|=|\mV{s+1}|-|\mathcal D_s|+|\mathcal D_s|=|\mV{s+1}|.$$

Since the backward construction preserves cardinality at every stage, Lemma~\ref{lem:terminal_active_set} gives $|\mV{0}|=|\mV{N}|=B$. Lemma~\ref{lem:backward_linking} then gives a linking of $\mV{N}$ onto $\sV_{-1}$.
\end{proof}

It remains to establish the existence of a valid configuration with nonnegative margins.  Note that once $C_{s+1},\ldots,C_{N-1}$ have been given, the demand set $J_s$ is uniquely determined. We therefore choose the sets $C_s$ in decreasing order of $s$, with $|C_s|=|J_s|$ at each stage. We use the recency order to compare the candidate sets at different stages.

\begin{definition}
\label{def:recency_candidate_pools}
For every $0\leq s<N$, define $$A_s\triangleq\sH_s\setminus\mathbf T_{s+1}.$$
Since $\mathbf T_{s+1}\setminus\mathbf T_s$ is either $\{F_s\}$ or empty and $F_s\notin\sH_s$, we have
$$|A_s| =d-|\sH_s\cap\mathbf T_s|\geq d-|\mathbf T_s|.$$

Let $L_s$ consist of the first $d-|\mathbf T_s|$ nodes of $A_s$ under the order $\prec_s$. In particular, if $|\mathbf{T}_s|=d$, then $L_s$ is empty.
\end{definition}

\begin{lemma}
\label{lem:backward_prefix_persistence}
Let $0\leq s<t<N$, and let $i\in L_t$ satisfy $i\notin\sF{s+1,t}$. Then $i\in A_s$ if and only if $i\in L_s$.
\end{lemma}

\begin{proof}
Since $L_s\subseteq A_s$, it suffices to prove that $i\in A_s$ implies $i\in L_s$. 

Suppose for contradiction that $i\in A_s$ while $i\notin L_s$. By the definition of $L_s$, every node of $L_s\cup\{F_s\}$ precedes $i$ under $\prec_s$. 
Since $i\notin\sF{s+1,t}$, every node of $L_s\cup\{F_s\}$ also precedes $i$ under $\prec_t$. As $i\in L_t\subseteq\sH_t$, each such node either equals $F_t$ or belongs to $\sH_t$. The definition of $A_t$ therefore gives
$$(L_s\cup\{F_s\})\setminus \bigl(\{F_t\}\cup\mathbf T_{t+1}\bigr)\subseteq A_t.$$

Since $F_s\notin L_s$, the set $L_s\cup\{F_s\}$ has $|L_s|+1$ nodes. Since $(L_s\cup\{F_s\})\cap\mathbf T_s=\varnothing$ and $\mathbf T_{t+1}\subseteq\mathbf T_t\cup\{F_t\}$, we have
$$(L_s\cup\{F_s\})\cap\bigl(\{F_t\}\cup\mathbf T_{t+1}\bigr)
\subseteq
\{F_t\}\cup(\mathbf T_t\setminus\mathbf T_s).$$
It follows that
$$
\begin{aligned}
\left|(L_s\cup\{F_s\})\setminus\bigl(\{F_t\}\cup\mathbf T_{t+1}\bigr)\right|
&\geq |L_s|+1-\bigl(1+|\mathbf T_t\setminus\mathbf T_s|\bigr)\\
&=d-|\mathbf T_t|\\
&=|L_t|.
\end{aligned}
$$

Therefore, there are at least $|L_t|$ nodes of $A_t$ preceding $i$ under $\prec_t$, which contradicts the assumption $i\in L_t$. Thus $i\in L_s$, completing the proof.
\end{proof}

Choosing $C_s\subseteq A_s$ ensures the first validity condition. For the second condition, suppose that $i\in A_s$ has already been chosen in some $C_m$ with $m>s$ and $p_m=p_s$. Then node $i$ may be included in $C_s$ only if it fails between stages $s$ and $m$. We therefore define $W_s$ by this condition as follows.

\begin{definition}
\label{def:static_conflicts}
Fix a configuration $\mathbf C$ and a stage $0\leq s<N$. Define
$$W_s\triangleq\bigl\{i\in A_s\bigm|\exists\,m:\ s<m<N,\ p_m=p_s,\ i\in C_m\setminus\sF{s,m}\bigr\}.$$
\end{definition}

\begin{lemma}
\label{lem:static_conflict_localization}
Fix a configuration $\mathbf C$ and a stage $0\leq s<N$, and suppose that $C_m\subseteq L_m$ for every $s<m<N$. Then $W_s\subseteq L_s$. If $s$ is $p$-terminal, then $W_s=\varnothing$. Otherwise, $W_s\subseteq L_{\sigma_s}\setminus\sF{s,\sigma_s}$.
\end{lemma}

\begin{proof}
If $s$ is $p$-terminal, no stage $s<m<N$ satisfies $p_m=p_s$ and thus $W_s=\varnothing$. It follows directly that $W_s\subseteq L_s$.

Suppose now that $s$ is $p$-extendable. Fix $i\in W_s$ and choose a stage $s<m<N$ such that $p_m=p_s$ and $i\in C_m\setminus\sF{s,m}$. Since $i\in A_s$, $i\in C_m\subseteq L_m$ and $i\notin\sF{s+1,m}$, applying Lemma~\ref{lem:backward_prefix_persistence} to stages $s$ and $m$ gives $i\in L_s$ and consequently $W_s\subseteq L_s$.

It remains to show that $i\in L_{\sigma_s}\setminus\sF{s,\sigma_s}$. The definition of $\sigma_s$ gives $m\geq\sigma_s$. If $m=\sigma_s$, this follows directly from $i\in C_{\sigma_s}\subseteq L_{\sigma_s}$ and $i\notin\sF{s,\sigma_s}$. 

Now suppose $m>\sigma_s$. Since $i\notin\sF{s,m}$, we have $i\ne F_{\sigma_s}$, and Lemma~\ref{lem: recency_monotonicity} gives $\tau_{\sigma_s}(i)\leq\tau_m(i)$. Together with $i\in L_m\subseteq\sH_m$, this gives $1\leq\tau_{\sigma_s}(i)\leq d$, and therefore $i\in\sH_{\sigma_s}$. Moreover, $i\in A_m$ gives $i\notin\mathbf T_{m+1}$, and we have $i\notin\mathbf T_{\sigma_s+1}$ since $\mathbf T_{\sigma_s+1}\subseteq\mathbf T_{m+1}$. Thus $i\in A_{\sigma_s}$, and Lemma~\ref{lem:backward_prefix_persistence} applied to stages $\sigma_s$ and $m$ gives $i\in L_{\sigma_s}$. Since $i\notin\sF{s,m}$, we conclude that $i\in L_{\sigma_s}\setminus\sF{s,\sigma_s}$.
\end{proof}

The following lemma ensures that $L_s\setminus W_s$ contains enough nodes to choose $C_s$ with $|C_s|=|J_s|$.

\begin{lemma}
\label{lem:static_certificate_capacity}
Fix a configuration $\mathbf{C}$ and a stage $0\leq s<N$, and suppose that $C_m\subseteq L_m$ for every $s<m<N$. Then
\[
|J_s|+|W_s|\leq|L_s|.
\]
\end{lemma}

\begin{proof}
We first suppose that $W_s=\varnothing$. It suffices to prove that $|J_s|\leq|L_s|$. If $s$ is $\mathbf K$-terminal, we have $F_s\notin\sF{s+1,N-1}$. Thus the nodes of $\mathbf K$ that follow $F_s$ under $\prec_{N-1}$ are exactly those that do not fail during stages $s,\ldots,N-1$, namely the nodes of $\mathbf T_s$. It follows that
\[
|J_s|=q(F_s)=\min\{d-|\mathbf T_s|,\alpha\}
=\min\{|L_s|,\alpha\}\leq|L_s|.
\]

Suppose now that $s$ is not $\mathbf K$-terminal. The bound is immediate if $J_s=\varnothing$ or $|L_s|\geq\alpha$, since $J_s\subseteq[\alpha]$. We may therefore assume that $J_s\ne\varnothing$ and $|L_s|<\alpha$.

Let $s< m<\pi_s$ be the largest stage such that $F_s\in C_m $. By the assumption, $F_s\in  L_m$. The definition of $J_s$ gives $J_s\subseteq\sP{s+1,m}$. Since $m<\pi_s$, we have $F_s\notin\sF{s+1,m}$. 

For any $i\in\sF{s+1,m}$, by the definition of the recency order we have $i\prec_m F_s$. Since $F_s\in L_m\subseteq\sH_m$, every node $i\in\sF{s+1,m}\setminus\{F_m\}$ belongs to $\sH_m$ by the helper rule. For any such node $i$, if $i\in\mathbf T_{m+1}$, then $i\neq F_m$ implies $i\in\mathbf T_m$, while $i\in\sF{s+1,m}$ implies $i\notin\mathbf T_s$. Otherwise, $i\in A_m$ and $i\prec_m F_s$ give $i\in L_m\setminus\{F_s\}$ by the definition of $L_m$. Thus,
$$\sF{s+1,m} \subseteq \{F_m\} \cup(\mathbf T_m\setminus\mathbf T_s)\cup\bigl(L_m\setminus\{F_s\}\bigr).$$
Consequently,
$$\begin{aligned}
|\sF{s+1,m}| &\leq 1+|\mathbf T_m\setminus\mathbf T_s|+(|L_m|-1)\\
&=|L_s|.
\end{aligned}$$

Since $|\sF{s+1,m}|\leq|L_s|<\alpha$, Lemma~\ref{lem: distinct_choice_uniform} gives
$$|J_s|\leq|\sP{s+1,m}|=|\sF{s+1,m}|\leq|L_s|.$$

Suppose now that $W_s\neq\varnothing$. By Lemma~\ref{lem:static_conflict_localization}, stage $s$ is $p$-extendable and $W_s\subseteq L_{\sigma_s}\setminus\sF{s,\sigma_s}$. Fix an arbitrary $w\in W_s$.  Since $w\notin\sF{s,\sigma_s}$, every node $i\in\sF{s,\sigma_s}$ precedes $w$ under $\prec_{\sigma_s}$. For every $i\in\sF{s,\sigma_s}\cap A_{\sigma_s}$, the definition of $L_{\sigma_s}$ together with $w\in L_{\sigma_s}$ gives $i\in L_{\sigma_s}$. Since $W_s\cap\sF{s,\sigma_s}=\varnothing$, it follows that $\sF{s,\sigma_s}\cap A_{\sigma_s}\subseteq L_{\sigma_s}\setminus W_s$.

For every $i\in\sF{s,\sigma_s}\setminus\{F_{\sigma_s}\}$, Lemma~\ref{lem: non-helper} gives $i\in\sH_{\sigma_s}$. Such a node lies outside $\mathbf T_s$ and differs from $F_{\sigma_s}$, so the definitions of $A_{\sigma_s}$ and the terminal-node sets give that $i\notin A_{\sigma_s}$ if and only if $i\in\mathbf{T}_{\sigma_s}\setminus \mathbf{T}_s$. The preceding argument therefore gives
$$|L_{\sigma_s}\setminus W_s|\geq|\sF{s,\sigma_s}\cap A_{\sigma_s}|\geq |\sF{s,\sigma_s}|-1-|\mathbf T_{\sigma_s}\setminus\mathbf T_s|.$$
Using $|L_{\sigma_s}|=|L_s|-|\mathbf T_{\sigma_s}\setminus\mathbf T_s|$, we have
$$\begin{aligned}
|W_s|&=|L_{\sigma_s}|-|L_{\sigma_s}\setminus W_s|\\
&\leq |L_{\sigma_s}|-|\sF{s,\sigma_s}|+1+|\mathbf T_{\sigma_s}\setminus\mathbf T_s|\\
&=|L_s|-|\sF{s,\sigma_s}|+1.
\end{aligned}$$

It remains to show that $|J_s|\leq|\sF{s,\sigma_s}|-1$. By Corollary~\ref{coro: p_pair_max}, we have $\pi_s\geq\sigma_s$.

If $\pi_s=\sigma_s<N$, stage $s$ cannot be $\mathbf{K}$-terminal and the definition of $J_s$ therefore gives $J_s\subseteq\sP{s+1,\sigma_s-1}$. Moreover, we have $|\sF{s,\sigma_s}|\leq\alpha$ by Corollary~\ref{coro: p_pair_max}. The definition of $\pi_s$ implies that $\sF{s+1,\sigma_s-1}=\sF{s,\sigma_s}\setminus\{F_s\}$. Lemma~\ref{lem: distinct_choice_uniform} therefore gives
$$|J_s| \leq|\sP{s+1,\sigma_s-1}|=|\sF{s+1,\sigma_s-1}| =|\sF{s,\sigma_s}|-1.$$

If $\pi_s>\sigma_s$, Corollary~\ref{coro: p_pair_max} gives $|\sF{s,\sigma_s}|=\alpha+1$. Then $J_s\subseteq [\alpha]$ yields
$$|J_s|\leq\alpha=|\sF{s,\sigma_s}|-1.$$

Combining the bounds on $|J_s|$ and $|W_s|$ gives
$$|J_s|+|W_s|\leq\bigl(|\sF{s,\sigma_s}|-1\bigr)+\bigl(|L_s|-|\sF{s,\sigma_s}|+1\bigr)=|L_s|,$$
which completes the proof.
\end{proof}

Using the preceding capacity bound, we construct the sets $C_s$ in decreasing order of $s$ and show that the resulting configuration is valid and has zero margin at every stage.

\begin{theorem}
\label{thm:zero_margin_configuration}
There exists a valid configuration $\mathbf C$ such that $ \rho_s=0$ for every $0\leq s<N$.
\end{theorem}

\begin{proof}
We construct the sets $C_s$ in decreasing order of $s$. Suppose that $C_{m}\subseteq L_{m}$ has been choosen for every $s<m<N$. Since $J_s$ and $W_s$ depend only on this suffix, the remaining sets may be taken to be empty when applying the preceding lemmas.

By Lemmas~\ref{lem:static_conflict_localization} and~\ref{lem:static_certificate_capacity}, we have $W_s\subseteq L_s$ and
$$|L_s\setminus W_s|=|L_s|-|W_s| \geq|J_s|.$$
We therefore choose a set $C_s$ satisfying
$$C_s\subseteq L_s\setminus W_s,\qquad |C_s|=|J_s|.$$

Since $J_s$ and $W_s$ are independent of the choices at stages $s$ and earlier, these relations hold for the completed configuration. Decreasing induction therefore yields a configuration satisfying them at every stage.

We next verify validity. Since
$$C_s\subseteq L_s\subseteq A_s=\sH_s\setminus\mathbf T_{s+1},$$
the first validity condition holds.

For the second condition, suppose for contradiction that there exist stages $0\leq r<m<N$ and a node $i\in C_r\cap C_m$ such that $p_r=p_m$ but $i\notin\sF{r+1,m-1}$. Since $i\in C_r\subseteq\sH_r$ and $i\in C_m\subseteq\sH_m$, we also have $i\neq F_r$ and $i\neq F_m$, and thus $i\notin\sF{r,m}$. Together with $i\in C_r\subseteq A_r$ and $p_r=p_m$, this gives $i\in W_r$. This contradicts $C_r\subseteq L_r\setminus W_r$. Thus, the second validity condition also holds, and $\mathbf C$ is valid.

Finally, the construction gives
$$ \rho_s=|C_s|-|J_s|=0 $$
for every $0\leq s<N$, completing the proof.
\end{proof}

\begin{coro}\label{coro:recency_recovery_linking}
For every failure sequence, the signal-flow graph generated by Construction~\ref{cons: SFG} satisfies the recovery linking condition at every stage.
\end{coro}

\begin{proof}
        Let $G$ be the signal-flow graph whose helper sets and choice functions are determined by Construction~\ref{cons: SFG} for any given failure sequence. Since $B\leq k\alpha$, the initialization edges ensure that the recovery linking condition at stage $0$ is satisfied. For an arbitrary finite $N\geq 1$, Theorem~\ref{thm:uniform_generator} shows that the truncation of $G$ at $N$ is uniformly admissible. Theorem~\ref{thm:zero_margin_configuration} and Corollary~\ref{coro:configuration_linking} then give the linking of $\mV{N}$ of size $B$ onto $\sV_{-1}$ for any set $\mathbf{K}$ of $k$ nodes. Therefore, $G$ satisfies the recovery linking condition at every stage.
\end{proof}

\section{Linear Representation Based on Rank Requirements}

\label{sec:rank_requirements}
By Corollary~\ref{coro:recency_recovery_linking}, at every stage the vertices on any $k$ nodes contain a set of $B$ vertices that can be linked onto $\sV_{-1}$. We now determine which rank conditions the global encoding vectors must satisfy at each stage to maintain recovery after any sequence of repairs, without requiring a full linear representation of the gammoid.

Consider the repair from stage $t$ to stage $t+1$. Given a rank requirement for recovery at stage $t+1$, we determine which rank conditions must hold at stage $t$. 

\begin{definition}[Rank requirement]
\label{def:rank_demand}
Let $\mathcal J=[n]\times[\alpha]$ be the set of storage coordinates. At each stage, a set $X\subseteq\mathcal J$ indexes a set of vertices in the signal-flow graph. For an integer $0\le c<B$, the pair $(X,c)$ specifies a \emph{rank requirement} for the current repair state. It requires the encoding vectors at these vertices to have rank at least $B-c$.

In particular, for any set $\mathbf K\subseteq[n]$ of $k$ nodes, we call $(\mathbf K\times[\alpha],0)$ the \emph{recovery requirement} for $\mathbf K$. The corresponding graph condition is that a set of $B$ vertices on these nodes can be linked onto the set of source vertices.
\end{definition}

Let $\Sigma$ be the set of repair states generated by Construction~\ref{cons: SFG}, starting from the fixed initial state. For the repair from stage $t$ to stage $t+1$, write $\sigma=(\prec_{t-1},g_{t-1})$ and $\sigma'=(\prec_t,g_t)$. Given the failed node $F\in[n]$, the recency construction uniquely determines the next state $\sigma'$, the helper set $\mathcal H$, and the uniform choice value $p$. We denote this transition by $\sigma\xrightarrow{F}\sigma'$. The set of downloaded coordinates is $P=\{(i,p):i\in\mathcal{H}\}\subseteq\mathcal{J}$.

Let $E=(\be(i,j))_{(i,j)\in\mathcal J}$ be the family of global encoding vectors with $\be(i,j)\in\mathbb F_q^B$. For $X\subseteq\mathcal J$, let $\operatorname{rk}_E(X)$ and $\Span_E(X)$ denote the rank and span of the corresponding vectors, respectively. We say that $E$ \emph{satisfies the rank requirement} $(X,c)$ if $\operatorname{rk}_E(X)\ge B-c$.

Let $E$ and $E'$ denote the encoding vectors before and after the repair, respectively. The repair rule gives
\[
\be'(i,j)=\be(i,j)\quad(i\ne F),\qquad
\be'(F,j)=\sum_{i\in\mathcal{H}}b(i,j)\be(i,p),\quad j\in[\alpha].
\]
We therefore choose the newcomer's encoding vectors from $\Span_E(P)$. For each chosen vector, its coefficients in a linear combination of the downloaded vectors give the local encoding coefficients.

Fix a rank requirement $(X,c)$ for state $\sigma^{\prime}$. We partition $X$ into the coordinates $X_s=X\setminus(\{F\}\times[\alpha])$ on the surviving nodes and the coordinates $X_n=X\cap(\{F\}\times[\alpha])$ on the newcomer.

Over all choices of $E'$ allowed by the repair rule, we have
\[
\max_{E'}\operatorname{rk}_{E'}(X)
\leq
\min\bigl\{\operatorname{rk}_E(X_s)+|X_n|,\,
           \operatorname{rk}_E(X_s\cup P)\bigr\},
\]
since adding the $|X_n|$ newcomer vectors increases the rank by at most $|X_n|$ and all these vectors lie in $\Span_E(P)$. To attain this bound, we consider the image of $\Span_E(P)$ in the quotient by $\Span_E(X_s)$, which has dimension $\operatorname{rk}_E(X_s\cup P)-\operatorname{rk}_E(X_s)$. We can therefore choose $r=\min\bigl\{|X_n|,\operatorname{rk}_E(X_s\cup P)-\operatorname{rk}_E(X_s)\bigr\}$ vectors from $\Span_E(P)$ whose images in the quotient are linearly independent. We use these vectors as the encoding vectors at $r$ distinct coordinates in $X_n$ and use the zero vector at every other newcomer coordinate. The rank of $X$ is then exactly $\operatorname{rk}_E(X_s)+r$, attaining the upper bound.

Thus, for a given requirement $(X,c)$ after the repair, a choice of $E'$ satisfying both the repair rule and the rank requirement $(X,c)$ exists if and only if
\begin{equation}\label{eqrank_pre}
\operatorname{rk}_E(X_s)\ge B-c-|X_n|,
\qquad
\operatorname{rk}_E(X_s\cup P)\ge B-c.
\end{equation}

In the signal-flow graph, each surviving coordinate in $X_s$ has a carry-forward edge from the same coordinate before the repair, and all newcomer vertices are linked by the repair edges to the same vertex set $P$. Thus, for a given target requirement $(X,c)$ after the repair, we obtain the two conditions in~\eqref{eqrank_pre} which depend only on the current repair state $\sigma$ and the failed node $F$.

When we choose the encoding vectors for state $\sigma$, the next failed node is unknown. The current vectors must therefore satisfy the rank conditions obtained by applying~\eqref{eqrank_pre} to the requirements of every possible next state. We associate a family of rank requirements $\mathscr R_\sigma$ with each repair state $\sigma$ and use this family whenever the state occurs.

\begin{definition}[Family of rank requirements]
\label{def:backward_rank_requirements}
For each repair state $\sigma\in\Sigma$, let $\mathscr R_\sigma$ initially consist of all recovery requirements $(\mathbf K\times[\alpha],0)$ with $|\mathbf K|=k$.

For each allowed transition $\sigma\xrightarrow{F}\sigma'$, consider each requirement $(X,c)$ currently in $\mathscr R_{\sigma'}$. Following~\eqref{eqrank_pre}, add $(X_s\cup P,c)$ to $\mathscr R_\sigma$. If $c+|X_n|<B$, also add $(X_s,c+|X_n|)$ to the same family. Continue until no allowed transition yields a new requirement.
\end{definition}

There are at most $|\Sigma|2^{n\alpha}B$ choices for the state $\sigma$, the coordinate set $X$, and the parameter $c$. Therefore the above process terminates.

For each $(X,c)\in\mathscr R_\sigma$, fix a generation chain from a recovery requirement to $(X,c)$. This chain corresponds to a sequence of repairs and the recovery requirement for a set of $k$ nodes at the end of that sequence. By~\eqref{eqrank_pre}, each backward step gives a necessary condition for the requirement to which it is applied. Thus, satisfying $(X,c)$ in state $\sigma$ is necessary for recovery from these $k$ nodes after this sequence of repairs. We now use the linking given by the recovery linking condition on these nodes at the end of the sequence to obtain the corresponding lower bound on the gammoid rank of $X$.

\begin{lemma}
\label{lem:linking_rank_requirements}
Consider any failure sequence and the signal-flow graph generated by Construction~\ref{cons: SFG}. Suppose the repair state at stage $t$ is $\sigma$. For every $(X,c)\in\mathscr R_\sigma$, the vertices indexed by $X$ at stage $t$ contain a set of $B-c$ vertices that can be linked into $\sV_{-1}$.
\end{lemma}

\begin{proof}
We proceed by induction on the length of a generation chain from a recovery requirement.

A generation chain of length zero gives a recovery requirement. By the recovery linking condition, the corresponding $k$ nodes have $B$ vertex-disjoint paths to stage $-1$ at every stage $t$.

Suppose the claim holds for all requirements with a generation chain of length $j$. Let $(Z,a)$ be such a requirement for state $\sigma'$. For an allowed transition $\sigma\xrightarrow{F}\sigma'$, we verify the claim for the requirements obtained by applying the backward rule to $(Z,a)$. Fix any failure history ending at stage $t$ in state $\sigma$, and extend it by taking $F$ as the next failed node. The state at stage $t+1$ is then $\sigma'$, and the induction hypothesis gives $B-a$ vertex-disjoint paths from $Z$ at stage $t+1$ to stage $-1$.

Let $Z_s$ and $Z_n$ be the parts of $Z$ on the surviving nodes and the newcomer, respectively. Remove the first edge of each of the $B-a$ paths. A path that started in $Z_s$ now starts at the same coordinate at stage $t$, while one that started in $Z_n$ now starts in $P$. The $B-a$ shortened paths therefore remain vertex-disjoint, start from $Z_s\cup P$ at stage $t$, and end at stage $-1$, as required for $(Z_s\cup P,a)$. If $a+|Z_n|<B$, the backward rule also gives $(Z_s,a+|Z_n|)$. Since the original paths had distinct starting vertices, at most $|Z_n|$ of them started in $Z_n$. Hence at least $B-a-|Z_n|$ of the shortened paths start in $Z_s$ at stage $t$, as required for this second requirement. All the shortened paths lie in the graph up to stage $t$, which is determined by the fixed failure history. This proves the claim for chains of length $j+1$.
\end{proof}

Let $\sigma_0$ be the initial repair state. Applying Lemma~\ref{lem:linking_rank_requirements} at stage $0$ gives $|X|\ge B-c$ for every $(X,c)\in\mathscr R_{\sigma_0}$. We use this inequality to choose initial encoding vectors that satisfy all the requirements in $\mathscr R_{\sigma_0}$.

\begin{lemma}
\label{lem:rank_requirements_initialization}
If $q\ge n\alpha$, there exist initial encoding vectors $E^{\mathrm{init}}$ satisfying every requirement in $\mathscr R_{\sigma_0}$.
\end{lemma}

\begin{proof}
Choose $n\alpha$ distinct elements $a_{i,j}\in\mathbb F_q$ and take
\[
\be^{\mathrm{init}}(i,j)
=\bigl(1,a_{i,j},a_{i,j}^2,\ldots,a_{i,j}^{B-1}\bigr)^{\mathsf T}.
\]
For any $r\le B$ distinct coordinates, the first $r$ entries of the corresponding vectors form an invertible Vandermonde matrix. Thus $\operatorname{rk}_{E^{\mathrm{init}}}(X)=\min\{|X|,B\}$ for every coordinate set $X$. Since $|X|\ge B-c$ for each $(X,c)\in\mathscr R_{\sigma_0}$, the initial vectors satisfy all these requirements.
\end{proof}

We now consider how to choose the newcomer vectors in each repair so that the same choice satisfies all target rank requirements.

To reduce the number of rank conditions to be maintained simultaneously, we may delete a requirement $(X,c)$ if the current family contains another requirement $(Y,c')$ satisfying $B-c'-|Y\setminus X|\ge B-c$. Indeed, the rank inequality $\operatorname{rk}_E(X)\ge\operatorname{rk}_E(Y)-|Y\setminus X|$ implies that any $E$ satisfying $(Y,c')$ also satisfies $(X,c)$, and the family still contains $(Y,c')$ after deleting $(X,c)$. It follows that any $E$ satisfying the reduced family also satisfies every requirement in the full family.

Consider a transition $\sigma\xrightarrow{F}\sigma'$ and suppose that the pre-repair encoding vectors $E$ satisfy $\mathscr R_\sigma$. By the construction of the full family, $E$ satisfies both rank conditions in~\eqref{eqrank_pre} for each target requirement $(X,c)\in\mathscr R_{\sigma'}$.

Fix a permutation $(\pi_1,\ldots,\pi_\alpha)$ of $[\alpha]$. At step $\ell$, we choose the newcomer vector $\be'(F,\pi_\ell)$. Let $D_0=\mathcal J\setminus(\{F\}\times[\alpha])$ be the set of surviving coordinates and let $D_\ell=D_{\ell-1}\cup\{(F,\pi_\ell)\}$ for $1\le\ell\le\alpha$. It follows that $D_\alpha=\mathcal J$.

For any target requirement $(X,c)$, the vectors on $X\cap D_\ell$ are fixed after step $\ell$. Even if each remaining coordinate increases the rank by one, the final rank of $X$ can be at most $\operatorname{rk}_{E'}(X\cap D_\ell)+|X\setminus D_\ell|$. To obtain $\operatorname{rk}_{E'}(X)\ge B-c$, we maintain
\begin{equation}
\operatorname{\mathrm{rk}}_{E^{\prime}}(X\cap D_{\ell})+|X\setminus D_{\ell}|\ge B-c.
\label{eq:rank_invariant}
\end{equation}

For $\ell=0$, we have $X\cap D_0=X_s$ and $X\setminus D_0=X_n$, and the encoding vectors on $X_s$ remain unchanged during the repair. In this case, \eqref{eq:rank_invariant} directly follows from the first inequality in~\eqref{eqrank_pre}. After the vectors have been chosen at all coordinates, $D_\alpha=\mathcal J$, and \eqref{eq:rank_invariant} is exactly the target rank condition $\operatorname{rk}_{E'}(X)\ge B-c$.

Fix $\ell\in[\alpha]$ and suppose that~\eqref{eq:rank_invariant} holds for every target requirement after step $\ell-1$. For any target requirement $(X,c)$ with $(F,\pi_\ell)\notin X$, we have $X\cap D_\ell=X\cap D_{\ell-1}$ and $X\setminus D_\ell=X\setminus D_{\ell-1}$. Thus~\eqref{eq:rank_invariant} holds for $(X,c)$ at step $\ell$ for any choice of $\be'(F,\pi_\ell)$.

Now suppose $(F,\pi_\ell)\in X$, that is, $|X\setminus D_\ell|=|X\setminus D_{\ell-1}|-1$. If $\operatorname{rk}_{E'}(X\cap D_{\ell-1})+|X\setminus D_{\ell-1}|\ge B-c+1$, then~\eqref{eq:rank_invariant} still holds at step $\ell$ even if $\operatorname{rk}_{E'}(X\cap D_\ell)=\operatorname{rk}_{E'}(X\cap D_{\ell-1})$. If $\operatorname{rk}_{E'}(X\cap D_{\ell-1})+|X\setminus D_{\ell-1}|=B-c$, then maintaining~\eqref{eq:rank_invariant} requires $\be'(F,\pi_\ell)\notin\Span_{E'}(X\cap D_{\ell-1})$. Thus, when choosing $\be'(F,\pi_\ell)$, we need only consider the requirements that fall into the last case.

\begin{definition}[Tight requirement]
A rank requirement $(X,c)$ is \emph{tight at step $\ell$} if 
$$(F,\pi_{\ell})\in X,\quad\operatorname{\mathrm{rk}}_{E^{\prime}}(X\cap D_{\ell-1})+|X\setminus D_{\ell-1}|=B-c.$$ 
Among the sets $X\cap D_{\ell-1}$ corresponding to tight requirements $(X,c)$ at step $\ell$, let $\mathcal M_\ell$ consist of those that are maximal under inclusion.
\end{definition}

Suppose that the first $\ell-1$ newcomer vectors were chosen from $\Span_E(P)$ and~\eqref{eq:rank_invariant} holds for every requirement in $\mathscr R_{\sigma'}$ after step $\ell-1$. We now choose $\be'(F,\pi_\ell)$ from $\Span_E(P)$.

\begin{lemma}
\label{lem:tight_requirement_subspaces}
If $E$ satisfies $\mathscr R_\sigma$, then $\Span_E(P)\setminus\Span_{E'}(X\cap D_{\ell-1})$ is nonempty for every tight requirement $(X,c)\in\mathscr R_{\sigma'}$ at step $\ell$.
At the end of step $\ell$, \eqref{eq:rank_invariant} holds for all requirements in $\mathscr R_{\sigma'}$ if and only if
\[
\be'(F,\pi_\ell)\notin\bigcup_{A\in\mathcal M_\ell}\Span_{E'}(A).
\]
\end{lemma}

\begin{proof}
Fix a tight requirement $(X,c)$ at step $\ell$. By definition, $(F,\pi_\ell)\in X\setminus D_{\ell-1}$, which gives $\operatorname{rk}_{E'}(X\cap D_{\ell-1})=B-c-|X\setminus D_{\ell-1}|<B-c$. The encoding vectors on $X_s$ remain unchanged during the repair, and every other coordinate in $X\cap D_{\ell-1}$ is a newcomer coordinate whose vector has already been chosen from $\Span_E(P)$. Thus
\[
\Span_{E'}(X\cap D_{\ell-1})+\Span_E(P)
=\Span_E(X_s)+\Span_E(P)
=\Span_E(X_s\cup P).
\]
By the second inequality in~\eqref{eqrank_pre}, $\operatorname{rk}_E(X_s\cup P)\ge B-c$. Since $\operatorname{rk}_{E'}(X\cap D_{\ell-1})<B-c$, the preceding equality implies that $\Span_E(P)\setminus\Span_{E'}(X\cap D_{\ell-1})$ is nonempty. Choosing $\be'(F,\pi_\ell)$ from this set gives $\operatorname{rk}_{E'}(X\cap D_\ell)=\operatorname{rk}_{E'}(X\cap D_{\ell-1})+1$, as required by~\eqref{eq:rank_invariant} for $(X,c)$ at step $\ell$.

We next show that $X\cap D_{\ell-1}$ is contained in some $A\in\mathcal M_\ell$. Among the sets $Z\cap D_{\ell-1}$ corresponding to tight requirements $(Z,a)$ at step $\ell$, choose an inclusion-maximal set $A$ containing $X\cap D_{\ell-1}$. Such a choice exists since there are finitely many such sets and $X\cap D_{\ell-1}$ satisfies the condition. By definition, $A\in\mathcal{M}_{\ell}$. Since $X\cap D_{\ell-1}\subseteq A$, we have $\Span_{E'}(X\cap D_{\ell-1})\subseteq\Span_{E'}(A)$. For every tight requirement $(X,c)$, it follows that
\[
\Span_E(P)\setminus\bigcup_{A\in\mathcal M_\ell}\Span_{E'}(A)
\subseteq
\Span_E(P)\setminus\Span_{E'}(X\cap D_{\ell-1}).
\]
Thus any vector in $\Span_E(P)\setminus\bigcup_{A\in\mathcal M_\ell}\Span_{E'}(A)$ preserves~\eqref{eq:rank_invariant} at step $\ell$ for every target requirement.

Conversely, suppose $\be'(F,\pi_\ell)\in\Span_{E'}(A)$ for some $A\in\mathcal M_\ell$. By definition, $A=X\cap D_{\ell-1}$ for some tight requirement $(X,c)$. Then $\operatorname{rk}_{E'}(X\cap D_\ell)=\operatorname{rk}_{E'}(A)$, whereas tightness requires this rank to increase by one for~\eqref{eq:rank_invariant} to hold. Hence the inequality fails for $(X,c)$ at step $\ell$.
\end{proof}

By Lemma~\ref{lem:tight_requirement_subspaces}, we can choose a vector that preserves~\eqref{eq:rank_invariant} for all target requirements at step $\ell$ if and only if $\Span_E(P)\setminus\bigcup_{A\in\mathcal M_\ell}\Span_{E'}(A)$ is nonempty. A bound on $|\mathcal M_\ell|$ therefore gives a sufficient field size for the existence of such a vector. For this purpose we first bound the rank contributed by the surviving coordinates of a target requirement $(X,c)$. Define

\[
L(X_s):=\max\Bigl(\{0\}\cup
\bigl\{B-k\alpha+|X_s\cap(\mathbf K\times[\alpha])|
:\mathbf K\subseteq[n]\setminus\{F\},\ |\mathbf K|=k\bigr\}\Bigr).
\]
If $E$ satisfies $\mathscr R_\sigma$, the vectors on $\mathbf K\times[\alpha]$ have rank $B$ for any $k$ surviving nodes $\mathbf K$, and exactly $k\alpha-|X_s\cap(\mathbf K\times[\alpha])|$ of these $k\alpha$ coordinates lie outside $X_s$. It follows that $\operatorname{rk}_E(X_s)\ge B-k\alpha+|X_s\cap(\mathbf K\times[\alpha])|$. Taking the maximum over these bounds and zero gives $\operatorname{rk}_E(X_s)\ge L(X_s)$.

\begin{definition}[Candidate coordinate sets]
\label{def:candidate_coordinate_family}
For $1\le\ell\le\alpha$, the candidate family $\mathcal A_{\sigma,F,\ell}$ consists of the coordinate sets $X\cap D_{\ell-1}$ obtained from requirements $(X,c)\in\mathscr R_{\sigma'}$ that satisfy
\[
(F,\pi_\ell)\in X,\qquad
P\nsubseteq X\cap D_{\ell-1},\qquad
L(X_s)\le B-c-|X\setminus D_{\ell-1}|.
\]
\end{definition}

Let $w(\mathcal A_{\sigma,F,\ell})$ denote the largest $m$ for which there exist $A_1,\ldots,A_m\in\mathcal A_{\sigma,F,\ell}$ with $A_i\nsubseteq A_j$,  $i\ne j$.

\begin{lemma}
\label{lem:tight_family_width}
For every requirement $(X,c)$ that is tight at step $\ell$, the set $X\cap D_{\ell-1}$ belongs to $\mathcal A_{\sigma,F,\ell}$. Consequently, $|\mathcal M_\ell|\le w(\mathcal A_{\sigma,F,\ell})$.
\end{lemma}

\begin{proof}
For tight $(X,c)$ at step $\ell$, we have $(F,\pi_\ell)\in X$ by definition. By Lemma~\ref{lem:tight_requirement_subspaces}, $\Span_E(P)\setminus\Span_{E'}(X\cap D_{\ell-1})$ is nonempty, which implies $P\nsubseteq X\cap D_{\ell-1}$ since the encoding vectors on $P$ remain unchanged during the repair. Since $X_s\subseteq X\cap D_{\ell-1}$ and $(X,c)$ is tight at step $\ell$, we have
\[
L(X_s)\le\operatorname{rk}_E(X_s)
\le\operatorname{rk}_{E'}(X\cap D_{\ell-1})
=B-c-|X\setminus D_{\ell-1}|.
\]
It follows that $X\cap D_{\ell-1}\in\mathcal A_{\sigma,F,\ell}$ by Definition~\ref{def:candidate_coordinate_family}.

By definition, the members of $\mathcal M_\ell$ are pairwise incomparable under inclusion. Each member has the form $X\cap D_{\ell-1}$ for some tight requirement $(X,c)$ and therefore belongs to $\mathcal A_{\sigma,F,\ell}$. Thus we have $|\mathcal M_\ell|\le w(\mathcal A_{\sigma,F,\ell})$.
\end{proof}

To obtain a field-size bound that applies to every repair, we take the maximum of $w(\mathcal A_{\sigma,F,\ell})$ over all allowed transitions and all steps. Let
\begin{equation}
Q=\max_{\sigma\in\Sigma,\,F\in[n]}\ \max_{1\le\ell\le\alpha}w(\mathcal A_{\sigma,F,\ell}).
\label{eq:width}
\end{equation}

\begin{lemma}[Preserving rank requirements across one repair]
\label{lem:rank_repair_step}
Let $q\ge Q$ and fix any allowed repair transition $\sigma\xrightarrow{F}\sigma'$. If $E$ satisfies $\mathscr R_\sigma$, we can choose all $\alpha$ newcomer vectors from $\Span_E(P)$ so that $E'$ satisfies $\mathscr R_{\sigma'}$.
\end{lemma}

\begin{proof}
We choose the newcomer vectors in the order $\pi$. At $\ell=0$, the first inequality in~\eqref{eqrank_pre} gives~\eqref{eq:rank_invariant} for every target requirement. Suppose the first $\ell-1$ vectors have been chosen from $\Span_E(P)$ so that~\eqref{eq:rank_invariant} holds for every target requirement. By Lemma~\ref{lem:tight_requirement_subspaces}, it suffices to show that $\Span_E(P)\setminus\bigcup_{A\in\mathcal M_\ell}\Span_{E'}(A)$ is nonempty.

If $\mathcal M_\ell=\varnothing$, this difference is $\Span_E(P)$ and is nonempty. Otherwise, let $m=\dim\Span_E(P)$. By Lemma~\ref{lem:tight_requirement_subspaces}, $\Span_E(P)\setminus\Span_{E'}(A)$ is nonempty for each $A\in\mathcal M_\ell$, since $A=X\cap D_{\ell-1}$ for some tight requirement $(X,c)$. Thus $\Span_E(P)\cap\Span_{E'}(A)$ is a proper subspace of $\Span_E(P)$ and contains at most $q^{m-1}-1$ nonzero vectors. By Lemma~\ref{lem:tight_family_width} and~\eqref{eq:width}, $|\mathcal M_\ell|\le Q\le q$. Counting the zero vector only once in the union, we obtain

\[
\left|\Span_E(P)\cap\bigcup_{A\in\mathcal M_\ell}\Span_{E'}(A)\right|
\le 1+|\mathcal M_\ell|(q^{m-1}-1)
\le 1+q(q^{m-1}-1)
<q^m=|\Span_E(P)|.
\]
We can therefore choose $\be'(F,\pi_\ell)$ from $\Span_{E}(P)\setminus\bigcup_{A\in\mathcal{M}_{\ell}}\Span_{E^{\prime}}(A)$, which preserves~\eqref{eq:rank_invariant} for every target requirement at step $\ell$. Continuing in this way, we can choose all $\alpha$ newcomer vectors. Since $D_\alpha=\mathcal J$, \eqref{eq:rank_invariant} at the final step gives $\operatorname{rk}_{E'}(X)\ge B-c$ for every $(X,c)\in\mathscr R_{\sigma'}$.
\end{proof}

\begin{lemma}[An explicit bound on $Q$]
\label{lem:explicit_width_bound}
We have
\begin{equation}
Q\le \alpha!(\alpha+1)^d\sum_{j=0}^{k-1}\binom{n-d-1}{j},
\label{eq:rank_explicit_q}
\end{equation}
where $\binom{n-d-1}{j}=0$ for $j>n-d-1$.
\end{lemma}

\begin{proof}
For a coordinate set $X\subseteq\mathcal J$ and a node $i\in[n]$, let $X(i)=\{j\in[\alpha]:(i,j)\in X\}$. We first show that for every rank requirement $(X,c)$ in state $\sigma$, the family $\{X(i):i\in[n]\}$ forms a chain under inclusion. Moreover, $X(i)$ is either $\varnothing$ or $[\alpha]$ for each of the last $n-d-1$ nodes $i$ in the recency order of $\sigma$.

For a recovery requirement, each node has label set $\varnothing$ or $[\alpha]$, so both assertions hold. Suppose they hold for a requirement $(X,c)$ in state $\sigma'$, and consider the requirements it generates along $\sigma\xrightarrow{F}\sigma'$.

For $(X_s,c+|X_n|)$, the label set at $F$ becomes empty and all other label sets are unchanged, so they still form a chain. For $(X_s\cup P,c)$, each helper node $i$ has label set $X(i)\cup\{p\}$, where $p$ is the choice value for this repair. By the induction hypothesis, the sets $X(i)$ on the helper nodes form a chain. If $X(i)\subseteq X(j)$ for two helper nodes $i$ and $j$, then $X(i)\cup\{p\}\subseteq X(j)\cup\{p\}$. The other surviving nodes are the last $n-d-1$ nodes in the recency order of $\sigma'$. Their label sets are therefore either $\varnothing$ or $[\alpha]$ and are unchanged by the backward rule. Since the label set at $F$ is empty, the label sets on all $n$ nodes form a chain.

Now consider a node $i$ that follows the first $d+1$ nodes in the recency order of $\sigma$. If $i=F$, its label set is empty after the backward step. If $i\ne F$, it still follows the first $d+1$ nodes in $\sigma'$ after $F$ moves to the front. By Construction~\ref{cons: SFG}, the $d$ nodes immediately following $F$ in this order are the helper nodes. Hence $i\notin\mathcal H$, and its label set remains $X(i)$, which is either $\varnothing$ or $[\alpha]$ by the induction hypothesis. This completes the induction.

Now fix a repair transition $\sigma\xrightarrow{F}\sigma'$ and a step $\ell$. For each candidate coordinate set $A\in\mathcal A_{\sigma,F,\ell}$, fix a target requirement $(X,c)\in\mathscr R_{\sigma'}$ such that $A=X\cap D_{\ell-1}$, as in Definition~\ref{def:candidate_coordinate_family}. Note that the nodes outside $\mathcal H\cup\{F\}$ are precisely the last $n-d-1$ nodes in the recency order of $\sigma'$. Since each such node $i$ survives the repair, $A(i)=X(i)$ is either $\varnothing$ or $[\alpha]$. 

By the definitions of $\mathcal A_{\sigma,F,\ell}$ and $D_{\ell-1}$, we have $(F,\pi_\ell)\in X\setminus D_{\ell-1}$, which gives $L(X_s)\le B-c-|X\setminus D_{\ell-1}|<B$. Suppose $A$ contains all $\alpha$ coordinates on each node in a set $\mathbf K$ of $k$ nodes outside $\mathcal H\cup\{F\}$. Since these nodes survive the repair, $\mathbf K\times[\alpha]\subseteq X_s$. This choice of $\mathbf K$ gives $L(X_s)=B$, contradicting $L(X_s)<B$. Thus at most $k-1$ nodes $i$ outside $\mathcal H\cup\{F\}$ satisfy $A(i)=[\alpha]$.

Since the label sets $X(i)\subseteq[\alpha]$ form a chain under inclusion, we order the nodes as $i_1,\ldots,i_n$ such that $X(i_1)\subseteq\cdots\subseteq X(i_n)$. We construct a permutation $\rho_{A}$ of $[\alpha]$ by listing the labels in $X(i_1), X(i_2)\setminus X(i_1), \ldots, X(i_n)\setminus X(i_{n-1}), [\alpha]\setminus X(i_n)$ in succession. Let $\rho_A([r])$ denote the set of the first $r$ labels in this permutation, with $\rho_A([0])=\varnothing$. By construction, $X(i)=\rho_A([|X(i)|])$ for every node $i$.

We group the candidate sets $A$ according to $\rho_A$ and $(|A(i)|)_{i\ne F}$. At each helper node $i$, we have $A(i)=X(i)=\rho_A([|A(i)|])$. The other surviving nodes are exactly the last $n-d-1$ nodes in the recency order of $\sigma'$. Therefore, $A(i)=X\left(i\right)\in\{\varnothing,[\alpha]\}$ and can be determined by $|A(i)|$. It follows that candidate sets in the same group contain the same coordinates on all surviving nodes.

For two candidate sets $A$ and $A'$ in the same group, it remains to compare $A(F)$ and $A'(F)$. Since $A(F)=\rho_A([|X(F)|])\cap\{\pi_1,\ldots,\pi_{\ell-1}\}$, it consists of the first $|A(F)|$ labels in the order induced by $\rho_A$ on $\{\pi_1,\ldots,\pi_{\ell-1}\}$. The same order applies to $A'(F)$ since $\rho_A=\rho_{A'}$. Thus if $|A(F)|\le |A'(F)|$, we have $A(F)\subseteq A'(F)$. It follows that $A\subseteq A'$ and therefore each group forms a chain under inclusion.

Pairwise incomparable candidate sets must belong to distinct groups, and thus $w(\mathcal A_{\sigma,F,\ell})$ is at most the number of groups. There are $\alpha!$ choices for $\rho_A$ and $\alpha+1$ choices for $|A(i)|$ at each of the $d$ helper nodes. On the remaining $n-d-1$ surviving nodes, it suffices to choose the nodes with $A(i)=[\alpha]$, of which there are at most $k-1$. Counting the groups gives
\[
w(\mathcal A_{\sigma,F,\ell})
\le \alpha!(\alpha+1)^d\sum_{j=0}^{k-1}\binom{n-d-1}{j}.
\]
Taking the maximum over all transitions and steps then gives~\eqref{eq:rank_explicit_q}.
\end{proof}

We compare the field-size bound in this section with the bound given by the full linear representation in Appendix~\ref{app:full_representation} for the same recency construction. For fixed $k,d,\alpha$ with $k\ge 2$ and $B>k$, the bound decreases from $\Theta(n^{B-1})$ for the full gammoid representation in Theorem~\ref{thm: linear_repre} to $\Theta(n^{k-1})$ in Theorem~\ref{thm: main}. 

Suppose that $k/n\to R\in(0,1)$. For all admissible $d$ and $\alpha$, the logarithms of the sufficient field-size bounds for the full linear representation and the linear representation based on rank requirements are $\Theta(n\alpha)$ and $\Theta\!\bigl(n\log(\alpha+1)\bigr)$, respectively. 

At last, the proof of Theorem~\ref{thm: main} is given below.

\begin{proof}[Proof of the Main Theorem]
Since $q\ge n\alpha$, we can choose initial encoding vectors satisfying $\mathscr R_{\sigma_0}$ by Lemma~\ref{lem:rank_requirements_initialization}.

Suppose the current encoding vectors $E$ satisfy $\mathscr R_\sigma$. When node $F$ fails, the recency construction specifies the next state $\sigma'$ and the coordinates $P$ to be downloaded. By Lemma~\ref{lem:explicit_width_bound} and~\eqref{eq:rank_field_size}, we have $q\ge Q$. We therefore choose the newcomer vectors from $\Span_E(P)$ such that $E'$ satisfies $\mathscr R_{\sigma'}$ by Lemma~\ref{lem:rank_repair_step}. By induction, the vectors satisfy the requirements of the current state at every stage of any failure sequence. In particular, by the recovery requirement, the encoding vectors on any $k$ nodes have rank $B$, and these nodes can therefore recover the original data.

Each helper node reads and sends the single symbol prescribed by the recency construction. Since the chosen newcomer vectors lie in $\Span_E(P)$, the newcomer can compute the corresponding symbols as linear combinations of the downloaded symbols. Each repair is therefore help-by-transfer. By Lemma~\ref{lem:recency_converse}, any functional-repair code using the same helper-selection rule must satisfy the classical cut-set bound. For storage $\alpha$ and $\beta=1$, this gives the file-size upper bound $B$ in~\eqref{file_size}, which our construction attains. Thus the repair bandwidth is optimal under this helper-selection rule, and the help-by-transfer repair is access-optimal.

Since $\beta=1$ and $\alpha$ can take every integer value from $d-k+1$ to $d$, the construction attains all corner points of the classical storage-bandwidth tradeoff.

To specify the local encoding coefficients, fix orders on the vectors in $\mathbb F_q^B$ and on the coefficient tuples. At each step we select the first vector in $\Span_E(P)$ for which~\eqref{eq:rank_invariant} holds for all target requirements, and take the first tuple that expresses this vector as a linear combination of the downloaded vectors. The choice is causal since it uses only the current state, the failed node, the current encoding vectors, and the vectors already chosen for the newcomer. For fixed parameters and field size, these data and the precomputed families of rank requirements occupy a bounded amount of memory.
\end{proof}

\appendices
\section{Full Linear Representation of the Gammoids}
\label{app:full_representation}

In this appendix we extend the method in~\cite{previous-paper} to repairs using a selected set of $d\le n-1$ helper nodes and obtain the field-size bound used for comparison in Section~\ref{sec:rank_requirements}.

For the repair transition from stage $t$ to stage $t+1$, let $\mathscr M_t=(\sX_t,\mathscr C_t)$ be the associated gammoid with ground set
\[
\sX_t=\{v_t(i,j):i\in[n]\setminus\{F_t\},\ j\in[\alpha]\}
      \cup\sV_{t+1}.
\]
The collection $\mathscr C_t$ consists of the subsets of $\sX_t$ that can be linked into $\sV_{-1}$ in the reversed signal-flow graph. Every path from $\sX_t$ to $\sV_{-1}$ is contained in the graph truncated to stage $t+1$. Therefore, $\mathscr M_t$ is determined by this truncated graph. A \emph{linear representation} of $\mathscr M_t$ over $\FF{q}$ is a family of vectors indexed by $\sX_t$ such that a subset is independent in $\mathscr M_t$ if and only if the corresponding vectors are linearly independent. Distinct elements of $\sX_t$ may index the same vector.

The following lemma shows that a full linear representation of $\mathscr M_t$ permits the repair operations in~\eqref{eq:transfer1}.

\begin{lemma}
For every $t\geq 0$, let $P_t=\{v_t(i,p_t(i)):i\in\sH_t\}$. Then for every $j\in[\alpha]$, the ranks in $\mathscr M_t$ satisfy
\[
\operatorname{rank}\bigl(P_t\cup\{v_{t+1}(F_t,j)\}\bigr)=\operatorname{rank}(P_t).
\]
If the global encoding vectors indexed by $\sX_t$ form a linear representation of $\mathscr M_t$, then the newcomer vectors satisfy~\eqref{eq:transfer1}, and the resulting repair is help-by-transfer. \label{lem:repair}
\end{lemma}

\begin{proof}
Fix $t\geq0$ and $j\in[\alpha]$, and let $\mathcal I$ be an independent subset of $P_t\cup\{v_{t+1}(F_t,j)\}$ of maximum cardinality. By the definition of rank, $\operatorname{rank}\bigl(P_t\cup\{v_{t+1}(F_t,j)\}\bigr)=|\mathcal I|$.

If $v_{t+1}(F_t,j)\notin\mathcal I$, then $\mathcal I\subseteq P_t$ and therefore the stated rank equality holds. Otherwise, take a linking of $\mathcal I$ into $\sV_{-1}$. In the reversed signal-flow graph, the path from the newcomer vertex starts with a repair edge to $v_t(i,p_t(i))$ for some $i\in\sH_t$. Removing the newcomer vertex from this path gives a linking of a subset of $P_t$ into $\sV_{-1}$, and vertex-disjointness ensures that this set has cardinality $|\mathcal I|$. Therefore $\operatorname{rank}(P_t)\geq|\mathcal I|$. Since $\mathcal I$ is a maximum-cardinality independent subset of $P_t\cup\{v_{t+1}(F_t,j)\}$, we also have $\operatorname{rank}(P_t)\leq|\mathcal I|$. It follows that both ranks equal $|\mathcal I|$.

If the corresponding global encoding vectors linearly represent $\mathscr M_t$, the rank equality implies that $\be_{t+1}(F_t,j)$ is a linear combination of the vectors $\be_t(i,p_t(i))$, $i\in\sH_t$, as shown in~\eqref{eq:transfer1}. Each helper node therefore directly reads and transmits one stored symbol, and the repair is help-by-transfer.
\end{proof}

If the signal-flow graph satisfies the recovery linking condition, a full linear representation also gives rank $B$ to the encoding vectors stored in any $k$ nodes at every stage, and thus the $\left(n,k\right)$ recovery property is satisfied. For the parameters of Theorem~\ref{thm: main} with $\beta=1$, the resulting codes attain the cut-set bound, and the help-by-transfer repair is therefore access-optimal. It remains to choose the local encoding coefficients so that the representation extends from one stage to the next over the same field.

\begin{theorem}
\label{thm: linear_repre}
Fix a causal repair rule with bounded memory. Suppose that the generated signal-flow graph satisfies the recovery linking condition for every failure sequence. Let $\FF{q}$ satisfy
\[
q\geq n\alpha,\qquad q>\binom{n\alpha}{B}-\binom{(n-1)\alpha}{B}.
\]
We can fix a common initialization for all failure sequences and choose the local encoding coefficients over $\FF{q}$ causally with bounded memory. For every failure sequence, the global encoding vectors generated by~\eqref{eq:transfer1} and~\eqref{eq:transfer2} linearly represent $\mathscr M_t$ on $\sX_t$ for every $t\geq0$.
\end{theorem}

\begin{proof}
We fix the same initialization for all failure sequences. Since $q\geq n\alpha$, we take the initial global encoding vectors as the columns of a $B\times n\alpha$ Vandermonde matrix with distinct evaluation points, and any collection of these vectors is linearly independent if and only if its size is at most $B$. By the initialization edges of the signal-flow graph, any vertex subset at stage $0$ of size at most $B$ can be linked into $\sV_{-1}$ and is therefore independent. Thus, for every subset of $\sV_0$, the corresponding indexed global encoding vectors are linearly independent if and only if that subset can be linked into $\sV_{-1}$.

Suppose now that for every subset of $\sV_t$ the corresponding indexed global encoding vectors are linearly independent if and only if that subset can be linked into $\sV_{-1}$. We show that, with the vectors at stage $t$ fixed, we can choose the $\alpha\times d$ matrix of local encoding coefficients so that the resulting vectors indexed by $\sX_t$ linearly represent $\mathscr M_t$.

By the recovery linking condition and $k\leq n-1$, the set of surviving vertices has rank $B$. Every independent set containing a newcomer vertex can therefore be extended to an independent set of size $B$ by adding surviving vertices. Since the vectors on the surviving coordinates are unchanged, it suffices to check the independent sets of size $B$ containing at least one newcomer vertex. A surviving vertex and its corresponding carry-forward vertex have the same vector and cannot both be initial vertices of a linking. Counting each surviving coordinate once gives at most $\binom{n\alpha}{B}-\binom{(n-1)\alpha}{B}$ such sets.

The newcomer vectors are formed from the $d$ transmitted vectors using an $\alpha\times d$ coefficient matrix. The single-step counting argument in~\cite{previous-paper} applies to any selected set of $d$ helper nodes, since the expansion of each newcomer vector uses only the vectors transmitted by those helper nodes. Applying this count to the $\alpha\times d$ coefficient matrix, we obtain the following upper bound on the number of matrices that fail to preserve independence,
\[
q^{\alpha d-1}\left[\binom{n\alpha}{B}-\binom{(n-1)\alpha}{B}\right],
\]
which is strictly smaller than the total number of coefficient matrices $q^{\alpha d}$ under the stated field-size condition. Dependent sets give linearly dependent vectors for every choice of coefficients by the vertex-cut argument of~\cite{previous-paper}. Consequently, there exists a coefficient matrix for which the updates in~\eqref{eq:transfer1} and~\eqref{eq:transfer2}, together with the unchanged vectors at stage $t$, give the required linear representation of $\mathscr M_t$.

Since $\sV_{t+1}\subseteq\sX_t$, this representation implies that, for every subset of $\sV_{t+1}$, the corresponding indexed global encoding vectors are linearly independent if and only if that subset can be linked into $\sV_{-1}$. Repeating this extension over the same finite field gives a single recursively generated family of global encoding vectors that represents $\mathscr M_t$ for every $t\geq0$.

By the induction hypothesis, a vertex set at stage $t$ can be linked into $\sV_{-1}$ if and only if its corresponding global encoding vectors are linearly independent. The edges from stage $t+1$ to stage $t$ in the reversed graph are determined by $F_t$, $\sH_t$, and the choice-function values $p_t(i)$ for $i\in\sH_t$. A subset of $\sX_t$ can be linked into $\sV_{-1}$ if and only if we can choose a predecessor for each of its vertices at stage $t+1$ such that the chosen predecessors and the vertices of the subset at stage $t$ are all distinct and together can be linked into $\sV_{-1}$. These edges and the linear independence relations among the global encoding vectors at stage $t$ therefore determine the independent sets of $\mathscr M_t$. This choice depends only on the $n\alpha$ current encoding vectors and the prescribed repair edges, whose number is independent of $t$. Hence the coefficients can be chosen causally with bounded memory.
\end{proof}

\section{Lean Formalization}
\label{app:lean}

The proof of Theorem~\ref{thm: main} has been formalized in Lean~4. We first prove that the signal-flow graph generated by Construction~\ref{cons: SFG} satisfies the recovery linking condition. Under the field-size condition~\eqref{eq:rank_field_size}, we then construct encoding vectors that satisfy the rank requirements of Section~\ref{sec:rank_requirements} after every repair. The formalization also includes the full linear representation of Appendix~\ref{app:full_representation}.

The statement of Theorem~\ref{thm: main} in \texttt{Verification/PaperMain.lean} is given below. Here \texttt{P} contains the code parameters and $\Bbbk$ is the finite field.
{\small\ttfamily
\begin{tabbing}
\hspace{1em}\=\hspace{1em}\=\hspace{1em}\=\hspace{1em}\=\kill
theorem paperMain\_explicit \{$\Bbbk$ : Type u\}\\
\>[Field $\Bbbk$] [Fintype $\Bbbk$]\\
\>(hq : max (P.n * P.$\alpha$)\\
\>\>(Nat.factorial P.$\alpha$ * (P.$\alpha$ + 1) \textasciicircum{} P.d *\\
\>\>\> $\sum$ j $\in$ Finset.range P.k, Nat.choose (P.n - P.d - 1) j) $\leq$\\
\>\>Fintype.card $\Bbbk$) :\\
\>$\exists$ (I : InitialData P $\Bbbk$)\\
\>\>(sel : StatefulSelector (P := P) ($\Bbbk$ := $\Bbbk$)),\\
\>\>RankRunSpecWithRepair P $\Bbbk$ I sel
\end{tabbing}
}
The initialization \texttt{I} and the rule \texttt{sel} for choosing the newcomer vectors are fixed for all failure sequences. At each repair, \texttt{sel} uses only the current rule state, the current encoding vectors, and the failed node. The conclusion \texttt{RankRunSpecWithRepair} gives the $(n,k)$ recovery property at every stage of every failure sequence, together with help-by-transfer and optimal access at each repair. It also gives a bound on the memory required by the construction. For every data file, the same coefficients that express the newcomer vectors in terms of the transmitted vectors give the symbols stored in the newcomer as linear combinations of the transmitted symbols.

\bibliographystyle{IEEEtran}
\bibliography{DStorage}

\end{document}